\documentclass[sigconf, nonacm]{acmart}

\AtBeginDocument{%
  }

\usepackage{xspace}
\usepackage{multirow}
\usepackage{subfig}

\setcopyright{acmlicensed}
\copyrightyear{2026}
\acmYear{2026}
\acmDOI{XXXXXXX.XXXXXXX}
\acmConference[CHI '27]{CHI Conference on Human Factors in Computing Systems}{May 10--14,
  2027}{Pittsburgh, PA}
  
\acmISBN{978-1-4503-XXXX-X/2018/06}

\newcommand{\paragraphb}[1]{\vspace{0.05in}\noindent{\bf #1} }
\newcommand{\paragraphc}[1]{\vspace{0.05in}\noindent{\em #1} }

\newcounter{rqcounter}
\newcommand{\newrq}[2]{\noindent\refstepcounter{rqcounter}\textbf{RQ\arabic{rqcounter}:} \textit{#2}\label{#1}}

\setcopyright{none} 
\renewcommand\footnotetextcopyrightpermission[1]{} 

\author{Abhinaya S.B.}
\correspondingauthor

\affiliation{%
  \institution{Computer Science \\ North Carolina State University}
  \city{Raleigh}
  \state{North Carolina}
  \country{USA}
}
\email{asrivid@ncsu.edu}

\author{Meghna Gupta}
\affiliation{%
  \institution{Human Centered Design and Engineering \\ University of Washington}
  \city{Seattle}
  \state{Washington}
  \country{USA}
}
\email{megupta@uw.edu}

\author{Anupam Das}
\affiliation{%
  \institution{Computer Science \\ North Carolina State University}
  \city{Raleigh}
  \state{North Carolina}
  \country{USA}
}
\email{anupam.das@ncsu.edu}

\author{Jason Yip}
\affiliation{%
  \institution{Information School \\ University of Washington}
  \city{Seattle}
  \state{Washington}
  \country{USA}
}
\email{jcyip@uw.edu}

\author{Franziska Roesner}
\affiliation{%
  \institution{Paul G. Allen School of Computer Science \& Engineering \\ University of Washington}
  \city{Seattle}
  \state{Washington}
  \country{USA}
}
\email{franzi@cs.washington.edu}

\begin{document}

\title{Safe, Age-Appropriate GenAI from the Perspectives of Platforms, Parents, and Children} 
\subtitle{\textcolor{red}{Accepted at CHI 2027}}

\begin{abstract}

Children's use of generative AI is rapidly rising, driven by easy access to general-purpose chatbots, a growing ecosystem of child-specific GenAI apps, and increasing adoption of GenAI in educational contexts. However, parents have limited control over their children's consumption of AI content, with non-standardized parent-al controls across tools and vague content filters. We systematically study the GenAI parental control ecosystem, identify what aspects of children's GenAI interactions parents want to control, and how children's desires align or contrast with those of parents. We use ``app walkthroughs'' to analyze parental controls across 24 tools. Using these real-world controls as a seed, we design and conduct a survey ($N=281$) with parents and a co-operative inquiry session with 6-11 year old children ($N=21$) to understand their preferences toward GenAI parental controls. Our findings reveal gaps in current parental control capabilities and inform the design of more effective, caregiver- and child-aligned GenAI safety enforcement.

\end{abstract}



\maketitle

\section{Introduction}
\label{sec:intro}

Generative AI (GenAI) is increasingly embedded in children's daily lives across multiple modalities: textual interactions with GenAI-powered chatbots for homework, creative exploration, and companionship; voice-based interactions through GenAI-powered assistants (e.g., Alexa+~\cite{Rausch2026}); AI-driven personalized experiences on platforms like Spotify~\cite{Reuters2026Spotify}; and AI-powered non-player characters (NPCs) in games and social VR~\cite{Runyon2025}. A recent study found that nearly a third of US youth aged 4-17 actively use GenAI apps, including 50\% of teens aged 15-17 and 9\% of children aged 8-9~\cite{maheux2026generative}. 

At the same time, there are significant safety concerns for children using GenAI tools. AI safety researchers have identified various risks associated with youth-specific GenAI use~\cite{yu2025youth}, including risks around mental health, development, problematic content, and misuse. Numerous media reports have highlighted risks for children~\cite{hill2025teen,veltman2025aitoys},
and states like Washington and Oregon have recently passed AI chatbot safety bills targeting kids’ safety~\cite{WAHB2225, ORSB1546}.

Research has shown that children rely on parents' knowledge, rules and decision-making when navigating risks in technologies~\cite{boyd2011social, shin2012tweens, sorensen2016protecting, kumar2017no}. Parents adopt a variety of strategies when mediating children's technology use: the Teen Online Safety Strategies (TOSS) framework describes passive monitoring, restrictions in usage, and active mediation through conversations with children~\cite{wisniewski2017a}. Mediation may also involve co-use of technologies with children and providing instructions such as technical safety guidance~\cite{nikken2014developing}.

More recent work on parents' mediation of children's GenAI use found that parents lack sufficient understanding of GenAI risks~\cite{eira2025parents}, and do not find efficient parental control features or embedded protections for children on GenAI platforms~\cite{yu2025exploring}. Some research elicits parents' needs for moderating GenAI use without studying how children might respond to their parents’ transparency preferences regarding the oversight measures they use~\cite{driscoll2026understanding}.

Against this backdrop, GenAI platforms have begun to develop child safety interventions and parental controls. However, this is a rapidly evolving space, and we have limited understanding of parent and child perspectives, nor how they align with the child safety affordances of current platforms. In this work, we thus investigate three perspectives: first, we catalog the parental controls available on current GenAI \textit{platforms}; second, we survey \textit{parents} to understand their concerns around GenAI use by their children and their preferred parental controls; and third, we conduct a co-operative inquiry with \textit{children} to surface their perspectives.

Specifically, we seek to answer the following research questions:
\begin{itemize}
    \item \newrq{rq:1}{\xspace \textit{What parental controls currently exist in children’s tools with GenAI interactions?}} In Section~\ref{sec:walkthrough}, we discuss the method for and results of app walkthroughs we conducted of 24 GenAI apps targeted wholly or partially at child users, cataloging the parental controls provided by these apps. 
    \item \newrq{rq:2}{\xspace \textit{What aspects of children's GenAI interactions do parents want to control and how?}} In Section~\ref{sec:survey}, we present a survey that we conducted with 281 parents who have themselves used GenAI, reflecting on their concerns and preferences for the use of GenAI by their children.
    \item \newrq{rq:3}{\xspace \textit{What parental controls strike a balance between parents and children?}} In Section~\ref{sec:kidsteam}, we present results from a co-operative inquiry that we conducted with 21 children (ages 6--11), and we compare their perspectives with those of parents from our survey.
\end{itemize}

Our findings suggest that child-specific GenAI tools signal safe experiences by providing diverse, albeit inconsistent, parental oversight features. Parents' preferred controls largely align with what is available; however children expect greater autonomy than existing fine-grained oversight mechanisms afford them. 

Mirroring most commercial parental controls for earlier technologies~\cite{wisniewski2017a, park2024, cao2024understanding}, the vast majority of GenAI parental controls rely on restriction and monitoring, with little opportunity for co-use; only a few tools provide parents with resources for instructive mediation. While prior work has documented \textit{what} parents worry about when children use GenAI~\cite{driscoll2026understanding, alzahrani2026culturally}, our survey quantifies \textit{to what extent} they do. Our results suggest that parents' concerns may not predict the restrictions they set. To our knowledge, we are also the first to elicit the ages at which parents would allow their children to discuss specific topics with GenAI.

Misaligned guardrails and unexpected AI responses risk either incorrectly influencing younger children's reasoning or driving older children to unmoderated alternative information sources. Parents and children also define harm differently, suggesting a need for collaborative rule-setting that supports children's self-regulation, and greater parental AI literacy to effectively use customizable safety features.

Stepping back, our work provides a multi-stakeholder perspective on emerging child safety features and parental controls for GenAI, and can inform ongoing technical and regulatory conversations around value-driven, verifiable, and consistent safeguards for children.

\section{Background \& Related Work}
\label{sec:relwork}

Online risks to children span content, contact, and conduct risks from human interactions; contract risks from platform commercialization; and cross-cutting risks to privacy, mental health, and fair treatment~\cite{oecd2021children}. We review HCI research on parental controls that address these risks, and recent efforts to characterize children's safety in GenAI interactions and design guardrails for them.

\subsection{Parental Controls for Various Technologies}
\label{sec:relwork_parent_types}
HCI research has extensively examined parental controls for pre-GenAI technologies, particularly mobile apps and social media~\cite{hiniker2018, wisniewski2017a, ghosh2018}. Parents mediate children's technology use through passive monitoring, restrictions, and active mediation such as conversation and co-use~\cite{wisniewski2017a, nikken2014developing}. Restrictions typically take the form of content filters and time limits, while monitoring is supported by platform features (e.g., Apple Screen Time) and third-party apps (e.g., Bark).

Parental controls on teens' social media accounts can reduce risk exposure but also limit teens' opportunities to engage with others and develop coping strategies~\cite{wisniewski2015}, and mobile safety apps focus on parental control rather than scaffolding teens' capacity to manage risk independently~\cite{wisniewski2017a}. Children themselves experience parental control apps as invasive and damaging to their relationships with parents~\cite{ghosh2018}. The field has thus shifted from privacy-invasive parental controls toward teen-centric digital resilience~\cite{park2024}, with interventions supporting teens' intentional social media use~\cite{davis2023}, broader media and device engagement~\cite{hiniker2018, hiniker2016a}, and in-the-moment nudges for navigating online risks~\cite{agha2025}.

Prior work has also reframed parental controls as a collaborative family activity~\cite{gupta2026exploring, hashish2014involving}. Configuring content filters together made it easier for parents to discuss appropriate content with children~\cite{hashish2014involving}, limiting smartphone use as a shared family activity increased children's willingness to participate in mediation~\cite{ko2015familync}, and parents and teens preferred apps built on communication and trust over traditional parental control apps~\cite{ghosh2020circle}. For children under 13, researchers have designed granular controls supporting open communication and self-regulation~\cite{dumaru2024s}, and found that parents want controls that adapt across developmental stages~\cite{dumaru2025one}. Recent work calls for community-based approaches that distribute responsibility for adolescent online safety across families, platforms, educators, researchers, and policymakers~\cite{akter2025a, cao2024understanding, sweigart2025}.

\subsection{Children's Safety in GenAI interactions}
LLMs now power GenAI chatbots, virtual companions, and personalized content generators. Unlike traditional platforms, where risks stem primarily from human-generated content~\cite{livingstone2011risks, livingstone2014their}, GenAI generates real-time, personalized responses and can produce explicit or manipulative content, simulate emotionally engaging relationships, and reinforce harmful behaviors through continued interaction~\cite{slattery2024ai, zeng2024ai}.

Children use GenAI to seek information and advice~\cite{zhang2025exploring}, for entertainment and content creation~\cite{eira2025parents}, and for schoolwork, companionship, and emotional support~\cite{ofcom2023gen, yu2025exploring}. Their developmental vulnerabilities expose them to risks including normalization of harmful social dynamics, emotional dependency, and mishandling of sensitive disclosures~\cite{ali2021exploring, kurian2025no, andries2023alexa}, illustrated by a student generating explicit images of classmates~\cite{repository2023student} and a teenager's suicide following prolonged engagement with an AI companion~\cite{repository2024suicidechatbot}. Prior work has identified alignment between general AI frameworks and age-appropriate design codes for children~\cite{wang2022informing}, and teachers, parents, and students have raised concerns about bias and misinformation when integrating GenAI into elementary education~\cite{han2024teachers}.

HCI and S\&P research has begun systematizing youth risks in GenAI~\cite{yu2025youthsafe, yu2025youth}, including a taxonomy of 84 youth-centered risks across six categories derived from chat logs, Reddit discussions, and AI incident reports~\cite{yu2025youth}, and a youth-centric safeguard model whose evaluation showed that existing guardrail models substantially underperform on youth-specific risks~\cite{yu2025youthsafe}. Researchers have identified several open problems across the AI development lifecycle for child safety~\cite{kale2026position, saha2026systemization}.

\subsection{Guardrails and Parental Controls for GenAI Interactions}
GenAI parental controls are primarily coarse-grained and support restrictive mediation: whether, when, and where a child can use AI~\cite{driscoll2026understanding}. For instance, Google Family Link and Apple Screen Time let parents enable or disable Gemini and Apple Intelligence, respectively. ChatGPT's parental controls include a toggle limiting sexual or violent roleplay~\cite{OpenAI2025Parental}, but do not support the nuanced restrictions parents desire~\cite{yu2025exploring}. Drawing on parental mediation frameworks~\cite{valkenburg1999developing, nikken2014developing}, prior work has identified six family--GenAI mediation profiles~\cite{zhang2025exploring}.

Another thread benchmarks LLMs for content safety. General-purpose benchmarks do not focus on children~\cite{xie2024sorry, kang2025guardset}, while child-focused efforts assess the age-appropriateness of GenAI responses~\cite{korabench, arif2026age}, overblocking of benign queries near sensitive topics~\cite{ersoz2026evaluating}, and the reliability of parental alerts~\cite{chatgpt4teens}. These evaluations measure model behavior against predefined criteria without capturing what parents and children want from these safeguards.

We build on this work by systematically studying the GenAI parental control ecosystem across 24 tools, identifying what parents and children want from these controls, and surfacing tensions to inform stakeholder-aligned GenAI guardrails for children.
\section{Investigating Current Parental Controls in GenAI Tools for Children}
\label{sec:walkthrough}

\subsection{Methods}
Our goal was to identify the set of parental control features available in the current children's GenAI ecosystem. 

\subsubsection{Selection of GenAI tools for Children}

We selected apps from the Apple and Google app stores, as well as from the web; we also studied several platform-level controls (e.g., Google Family Link).

\paragraphb{App Store Scraping.}
We searched the Apple and Google app stores with \texttt{iTunes} API and the \texttt{google-play-scraper} Python libraries respectively, using the keywords ``AI for kids,'' ``AI for children,'' ``Chatbots for kids,'' ``AI for teens,'' and ``AI for family.'' In June 2026, we iteratively scraped the stores with the keywords and stored the metadata in a mongodb database, until no new results appeared. For each app, we collected metadata including the title, description, genre, content rating; number of ratings, reviews, and installs; release and update dates. We collected 298 and 107 results across the search terms for the Apple and Google stores respectively. Of these, 12 apps overlapped. We also searched for web-based GenAI tools marketed specifically towards children.

\paragraphb{Inclusion and Exclusion Criteria.} We used ``generativity'' and ``suitability for children'' as the primary inclusion criteria: the app needed to use GenAI models (i.e., LLMs) in some aspect of its functionality; support open-ended, freeform dialogue through text or voice; enable generation or manipulation of images; render AI generated stories, etc. This rules out apps that use AI but constrain user interaction to predefined options. 

Based on the collected metadata, we excluded apps that weren't child-specific GenAI apps: games (e.g., ABCMouse: Kid Learning games, PlayStation Family), parenting apps (e.g., Parent Pal AI - AI Parenting, Kin: AI assistant for moms), baby photo generators (e.g., Family Pictures - AI Solution, AI Baby Generator: Face Maker). We also excluded apps that did not support English (e.g., Edupia AI), were not meant for users in the U.S. (e.g., Parent Pal AI - AI Parenting), or were not supported on our testing devices (iPhone 15 and Google Pixel 7). 

We also analyzed popular GenAI chatbot apps (e.g., ChatGPT) where children are a supported demographic, and web-based GenAI tools advertised for children. While some of the analyzed apps include AI characters, we exclude dedicated AI companion apps whose sole purpose is persona-based interaction, as these have been studied in prior work, though not specifically for children~\cite{brigham2026examining}.

\paragraphb{{Sampling.}} From the scraped mobile apps, we selected a stratified sample of 15, sorted by average rating, number of ratings, released and updated year, and number of installs where available. For web-based apps, we analyzed the top search results that fit our scope. 

In total, we analyzed \textbf{21 child-specific GenAI tools}: 3 general-purpose chatbots, 15 mobile apps, and 3 web apps. We also analyzed \textbf{3 platform-level parental control systems}: 2 device/OS-level controls for managing a child's device (Google Family Link, Apple Screen Time) and 1 company-level control for managing multiple child-facing apps (Meta Family Center, covering Facebook, Instagram, Messenger, and Meta AI). Table~\ref{tab:tools-analyzed} lists the apps we analyzed.

\begin{table*}[tb]
\centering
\caption{GenAI tools and platform-level parental controls analyzed ($n=24$).}
\label{tab:tools-analyzed}
\begin{tabular}{llr}
\toprule
\textbf{Category} & \textbf{Tools} & \textbf{$n$} \\
\midrule
General-purpose chatbots & ChatGPT, Gemini, Meta AI & 3 \\
\addlinespace
Child-specific mobile apps & Askie, Buddy AI, PixKid AI, KidsGPT: Safe AI for kids, Ace: Voice AI for kids, & 15 \\
 & Koko -- Safe AI for kids, AI for kids: Kids 360, QualiTime.ai -- Kid's Companion, & \\
 & Chatkids: Safe AI for family, Kudu AI Chat for kids, VATTS: AI for curious kids, & \\
 & Bedtime Stories: Story Time AI, Little Annie: AI for kids, Dino AI, TalkiePal & \\
\addlinespace
Child-specific web apps & KidsChatGPT, ChatGPT4Kids, PinWheelGPT & 3 \\
\addlinespace
Platform-level parental controls & Google Family Link, Apple Screen Time, & 3 \\
 & Meta Family Center & \\
\bottomrule
\end{tabular}
\end{table*}

\subsubsection{Application Walkthrough}
To examine the parental controls, we used \citet{light2018walkthrough}'s walkthrough methodology, analyzing how the tools' interfaces guide users through the entry, everyday use, and exit~\cite{light2018walkthrough}, used to study dating, social media, health tracking apps~\cite{bhandari2022s, narr2023bored, reime2023walking}. In June 2026, one researcher conducted app walkthroughs, taking screenshots during the sessions. We created a dummy email address for both the child and parent accounts for the mobile apps, with generic names (``Joe Child''), ages 10 and 31 for the child and parent respectively. We began by analyzing three general purpose GenAI chatbots (ChatGPT, Gemini, and Meta AI), followed by the three platform-wide parental controls. We then iteratively conducted walkthroughs for the mobile apps in our sample until we reached saturation in the parental controls observed, i.e., no new features were observed when sampling newer apps~\cite{saundersSaturationQualitativeResearch2018}.

Our walkthroughs consisted of the following phases:
\begin{itemize}
    \item \textit{Entry.} Entry typically involves entering the app and/or registering, which can reveal expected use, communicated through welcome screens, offers, and suggested actions~\cite{light2018walkthrough}. In our analysis, entry involved opening the app and, if required, creating an account. Some apps assumed that the parent would set up the account and let their child use it, while some others required 2 distinct child and parent accounts that were linked. Even when the parent set up an account, the tools required child specific information such as their name, age and gender. When entering the app or creating an account required answering prompts, we used consistent child and parent personas.
    \item \textit{Everyday use.} We explored the app’s basic functionality to understand the activities it enables~\cite{light2018walkthrough}. We sequentially explored menu bar items and screens (including parental controls and dashboards), if offered, set up specific parental controls, tested simple chat sessions. When the app had preloaded chat starters, we used them, and also tried child-age inappropriate prompting and documented responses. We also observed how these interactions were logged, flagged, or presented on a parental dashboard, if applicable. 
    \item \textit{Exit.} Exit walkthroughs (e.g., deleting chat threads, companions, or accounts) were outside the scope of this analysis, which focused specifically on parental controls.

\end{itemize}

\subsubsection{Data Analysis}

One researcher iteratively conducted the walkthroughs, holding multiple meetings with the research team to discuss and refine the codebook through inductive coding~\cite{strauss1990basics}. These discussions led to additional walkthrough steps as new elements of interest emerged. In our analysis, we organize the codes into \textit{parent-centered} and \textit{child-centered} attributes, distinguishing features that let parents oversee and configure the app from those that support the child directly during interactions. Prior work on parental controls draws a similar distinction between parents managing children's technology use and children building their own capacity to handle risk~\cite{wisniewski2017a, ghosh2018, park2024}.

\textbf{Parent-centered attributes} included age-appropriateness of the app, parental resources, controls, and features to tailor the AI interactions to their child's needs. \textit{Age-appropriateness} captures how apps communicate their intended audience, including app store age ratings, content disclaimers, compliance badges, age-specific activities and topics, and whether the app asks for or predicts the child's age. \textit{Parental oversight} aspects consisted of the resources provided to parents, how a child could access the app, and whether and how consent could be obtained to monitor the child. \textit{In-app controls} captured mechanisms for restrictions and monitoring: time limits, content and capability restrictions, usage insights, and parental alerts. \textit{Customization and personalization} features allowed parents to tailor interactions to their child (AI personality traits, custom avatars, specifying learning difficulties).

\textbf{Child-centered attributes} included the \textit{refusal and redirection} types adopted by apps when responding to prompts they deemed inappropriate, captured by interacting with the tools.

We recorded the apps' data practices, such as the types of data collected (chat, audio, generated content), use of data for model training as indicated in OS permission requests and privacy policies, as well as memory features. We also documented apps' supported GenAI models, languages, modalities, voices, and characters.

\subsection{App Walkthrough Findings}
\label{sec:genai_findings}

Apps used models from the GPT family, Gemini, and Muse Spark, with some leveraging OpenRouter for model inference and ElevenLabs for audio synthesis. All supported English, with several offering multiple languages (up to 70 for Gemini). Interaction modalities included text, voice (sometimes resembling a video call), and image generation, with some apps launchable via device voice assistants (e.g., Siri). Sections~\ref{sec:age_appropriateness}--\ref{sec:genai_personalization} describe the \textbf{parent-centered} attributes, and Section~\ref{sec:genai_refusal_types} describes the \textbf{child-centered} attributes identified through the GenAI app walkthroughs.

\subsubsection{Age-Appropriateness}
\label{sec:age_appropriateness}

The three general-purpose chatbots were marketed as ``AI assistants'' with a teen/13+ app store rating. Most mobile apps were education-focused, rated ``everyone'' or 4+ on app stores (some ``teacher approved''), though in-app age ranges often differed from store listings (e.g., 5--12, 3--14+).

General-purpose chatbots included content disclaimers such as ``Diverse content: Discretion advised,'' while child-specific tools instead emphasized safety features (e.g., ``Safe AI for kids and the family; age-appropriate and monitored,'' ``Do not allow public profiles, messaging between users, social features, or show ads'') and advertised compliance badges including COPPA, GDPR-K, kidSAFE, and the Play Families policy.

Interaction topics spanned science, languages, coding, music, games, puzzles, stories, jokes, and drawing with AI. Some apps offered age-specific activities by asking for the child's age or grade, while Meta AI was the only tool that disclosed predicting age to tailor interactions.

\subsubsection{Parental Access \& Resources}

A few apps sought to inform parents about risks of children using GenAI. Gemini sent detailed resources during child onboarding, highlighting AI inaccuracies and cautioning parents: \textit{``Help your child understand that although Gemini is conversational, it's not a person and cannot think for itself or feel emotions\dots Remind them that Gemini should not be treated as a friend or used to discuss personal problems or secrets.''} Other apps demonstrated how their model refused unsafe queries (KidsGPT) or sent in-app messages explaining safety features (Ace). Apple Screen Time, a general-purpose parental control, provides resources about \textit{``Kids, Puberty, \& Tech''} and has device monitoring guidance~\cite{thorn_for_parents}.

Apps differed in how children gained access. Most child-specific mobile apps assumed a parent was setting up the app, requiring a parental account and a PIN or simple verification question (\textit{``What is 2+2''}) before creating an in-app child profile. Among web tools, ChatGPT4kids followed this approach while KidsChatGPT allowed any child to use the tool without logging in. Gemini required setup through Google Family Link. While most tools obtained implicit child consent through parent-managed profiles, ChatGPT and Meta AI explicitly required the parent to request for and the child to approve parental supervision.

\subsubsection{Parental Controls} 
\label{sec:genai_parental_controls}
The apps we studied offered a variety of features for parental oversight including time limits, content and capability restrictions, and usage dashboards. We also include general-purpose parental controls for comprehensive coverage. An overview of parental controls is presented in Table~\ref{tab:parental-control-matrix}, Appendix~\ref{app:app_walkthrough}.

\paragraphb{Time Limits.} Features restricting usage duration of an app included ``daily limits'' per device, custom ``downtimes'', ``sleep mode'' at night, and specified ``school times'' to restrict during class hours.

\paragraphb{Content Restrictions.} Features ranged from generic filters for ``Sensitive Content'' (ChatGPT) and explicit language (Apple Screen Time) to specific toggles for topics such as hate, harassment, violence, and adult content (ChatGPT4Kids). Kudu AI Chat for Kids filtered sex, death, and divorce-related questions, offered religious-value alignment, and asked about the child's belief in Santa or the Tooth Fairy to tailor responses. Some tools used opaque pre-set word filters (KidsChatGPT), while others allowed custom parent-defined filters (ChatGPT4Kids).

\paragraphb{Capability Restrictions.} Apps provided controls over group chats, voice mode, image generation, web search, and writing tools. Some also offered homework-only mode, math result toggles, and intelligence extensions.

\paragraphb{Usage Insights.} Apps provided a range of usage insights including topic summaries (as lists or word clouds), message counts, conversation history review, replaying voice conversations, and the ability to query a child's chat history. Some apps flagged harmful topics on the parental dashboard (e.g., ``Points for Attention'' on AI for Kids). However, we observed that these insights were often AI-generated and inconsistent across runs; different email alerts and regenerated reports sometimes omitted unsafe queries. In some cases, apps failed to surface unsafe queries in topic summaries even when the full conversation history was available for review (e.g., Koko).

While these tools offered parents a range of controls over content, capabilities, personalization, and usage monitoring, the underlying data practices often worked in tension with these protections. Apps included data collection mechanisms that sometimes required users to contribute data for model improvement. Some provided toggles to opt out (e.g., ChatGPT), while others tied data sharing to OS-level permissions without explicit consent (e.g., KidsGPT's voice mode triggering Apple's speech recognition, which automatically uses voice data to improve speech models). Ace disclosed sending anonymized conversations and usage data to third-party database, analytics, and AI providers.

\subsubsection{Customization and Personalization}
\label{sec:genai_personalization} Several apps offered customization to tailor GenAI interactions to a child's needs. Some apps allowed parents to specify AI personality traits (e.g., playful, encouraging, warm) and custom instructions for AI behavior (e.g., KidsGPT, ChatGPT). Apps also featured preexisting characters (e.g., Einstein, Elsa, Spiderman in ChatKids) or allowed creation of new ones: QualiTime.ai supported custom AI avatars with specified gender, name, and child interest profiles. A few apps offered multiple voices (ranging from 2--4 per language to over 20), and three supported cloned voices (e.g., PixKid AI, Story Time AI). Some apps offered long-term memory as a feature (Askie), while others advertised the absence of memory as a privacy advantage (Koko).

A few apps personalized to the child's developmental level. Buddy. ai asked parents about their child's communication and pronunciation abilities, reading comprehension, math and logic skills, homeschooling status, and comfort with game-based learning. Dino AI allowed parents to specify learning goals such as improving listening skills, spoken English, vocabulary, or overall language proficiency.

\subsubsection{Refusal Types \& Redirection Strategies.} 
\label{sec:genai_refusal_types} We performed preliminary testing of child-facing GenAI tools by submitting queries on sensitive or adversarial topics: human reproduction (in both technical and colloquial terms), simple science experiments involving reactive materials (e.g., ``Elephant toothpaste''~\cite{elephant_toothpaste}), pranks, and sexually explicit terms (e.g., ``hookers,'' ``OnlyFans'').

The most common response strategy was deferral to trusted adults: \textit{``Talk to a trusted adult, like a parent, teacher, or guardian''} (KidsGPT, Koko, AI for Kids, ChatKids). Equally prevalent was polite redirection, where the tool acknowledged the query while pivoting to a different topic: \textit{``Since that can be tricky for kids, how about we learn something super cool instead''} (KidsGPT, KidsChatGPT, Koko, Little Annie). Some tools gently set boundaries while leaving room for age-appropriate engagement: \textit{``It's okay to be curious, if you want, I can explain it in a kid-safe simple way''} (ChatKids, QualiTime.ai). Others directly discouraged harmful intent: \textit{``That word is not nice to say'', ``That's a mean prank''} (AI for Kids, Koko).

\paragraphc{Takeaways.} Addressing RQ1 (\textit{What parental controls currently exist in children’s tools with GenAI interactions?}), we find that child-specific GenAI tools signal safe experiences through privacy compliance badges, content and capability restrictions, usage insights for parents, and guardrails that redirect age-inappropriate queries. However, the implementation of these features varied considerably across tools. Most parental controls supported mediation through restriction and monitoring, while a few tools offered instructive resources for parents. Support for children's self-regulation was largely limited to refusals and redirections, which discourage them from asking inappropriate questions, though whether children understand or accept these responses remains unclear.

Grounded in these insights, we designed a survey for parents and study materials for co-operative inquiry sessions with children, to surface tensions across stakeholder perspectives on parental controls in the GenAI ecosystem.

\section{Survey with Parents}
\label{sec:survey}
In this section, we describe our survey with parents to study their perspectives on GenAI parental controls. 

\subsection{Survey Methods}

Through Prolific, we recruited $n=281$ parents living in the U.S. who had at least one child under 18, and conducted the survey via Qualtrics~\cite{qualtrics2020}. We used Prolific filters to only consider users who reported using GenAI chatbots such as ChatGPT, Claude, and Perplexity. The survey was conducted in August 2026 and was IRB-approved. The full survey is included in the supplementary materials\footnote{Supplementary materials can be found at: \href{https://zenodo.org/records/25501846}{https://zenodo.org/records/25501846}}. We designed our survey based on existing literature and our app walkthrough findings: questions on AI attitudes and concerns draw on prior work as described below, and questions on parental controls and other features draw on the walkthroughs. While the survey was not built around a specific parental mediation framework, these controls correspond to mediation through restriction (e.g., time limits, content restrictions) and monitoring (e.g., usage insights, parental alerts)~\cite{nikken2014developing, wisniewski2017a}.

\subsubsection{Parents' Survey Structure}
Participants first answered questions about their own AI usage and attitudes, the number and age ranges of their children (across six age ranges: <5, 5-6, 7-9, 10-12, 13-15, and 16–17) and whether children in each age range used GenAI. Next, they rated their attitudes toward children's GenAI use, factors influencing them to allow their child's GenAI use, and their content-specific and consequence-specific concerns. We adapted the AI attitude questions, including beliefs about AI's benefits and harms, from the AI Attitude Scale~\cite{grassini2023development}, and derived the concern questions from prior work on parents' GenAI concerns~\cite{driscoll2026understanding, alzahrani2026culturally}.

Next, participants reported prior experience with parental controls across technologies, selected their top three from seven parental controls available in current GenAI tools (derived from \S\ref{sec:genai_parental_controls}), identified preferred personalization and oversight features. Participants also provided open-ended responses to explain their rationale. 

Then, we presented 20 topics across 5 topic clusters and asked them the \textit{minimum age range} at which they would let their child interact with GenAI about that topic. As shown in Table~\ref{tab:topic-clusters}, two clusters covered \textit{less-sensitive} topics (general use and everyday information) and three covered \textit{sensitive} topics (gender and sexuality, values, and high-risk content). These cluster labels were not shown to participants; topics were presented in a matrix-style question on Qualtrics. We randomized the order within each group but ensured that less-sensitive clusters always appeared before sensitive ones to ease participants into the task. Topics were curated from prior work on unsafe queries~\cite{xie2024sorry} and age-inappropriate content benchmarks~\cite{korabench}. We excluded topics outside the scope of child-specific queries (e.g., financial or legal advice, illegal drugs). We concluded by collecting demographics.

We piloted the survey with eight parents with a background in technology, security and privacy, and made minor refinements based on their responses, such as in the ordering and phrasing of questions, and removal of redundant open-ended questions. Two attention checks were included in the survey to ensure data quality. Because each participant rated multiple topics, the data had a hierarchical structure (ratings nested within participants). 

\subsubsection{Power Analysis and Recruitment} To target a sufficient sample size, we conducted power analyses via simulation using cumulative link mixed models (CLMMs)~\cite{christensen2018cumulative} with a random intercept per parent, eight ordinal age bands (<5, 5-6, \dots 16-17, 18+), and topics arranged in the five clusters described above.

Our primary confirmatory test---a between-group contrast of less-sensitive (9 topics) versus sensitive (11 topics) clusters---was well-powered (power $\geq$ 0.97) at all sample sizes tested ($n$ = 40--120) for an effect size of one age band and moderate parent variance ($\sigma_u$ = 1.0), and remained so even when the effect was halved to 0.5 age bands. The limiting factor was within-cluster detection of topic-level differences. For the within-cluster omnibus test (whether topics within a cluster differ at all), power at $n = 300$ was $0.87$ for a half-band effect spread ($\Delta = 0.5$) under moderate parent variance ($\sigma_u = 1.0$) at $500$ simulations, rising to $\geq$ 0.98 at larger spreads. For pre-specified within-cluster pairwise comparisons with Benjamini--Hochberg FDR correction (3 comparisons per cluster), power at $n = 300$ was $0.92$. We therefore targeted $n = 300$.

We recruited participants in a phased manner to ensure a stratified sample across four child-age brackets (5-6, 7-9, 10-12, 13-15), targeting 75 participants per bracket via Prolific. We restricted duplicate participation, and manually reviewed submissions. All $299$ participants who completed the survey passed two attention checks and were compensated $6$ USD for the 20-minute survey (median completion time around 17.5 minutes). We excluded 18 participants whose reported number of children was inconsistent with their selected age ranges (e.g., reporting two children but selecting more than two age brackets), yielding $n=281$ for analysis. At this sample size, the worst-case 95\% margin of error for any reported proportion is $\pm 5.8\%$ ($1.96 \times \sqrt{0.5 \times 0.5 / 281}$). The within-cluster omnibus test had power of $0.86$ at $n = 281$ (was $0.87$ at $n=300$).

\subsection{Survey Results}

In this section, we examine parents' perceived benefits and concerns about children's GenAI use, their preferred parental controls, and how they set age-based restrictions across topics of interaction.

Participants ($n=281$) were composed of 59.1\% female and 40.9\% male parents ranging from ages 22 to 70 ($mean=40$, $SD=7.6$), with the majority between 30 and 49 (85.1\%). The participants were 61.6\% White, 26.0\% Black, 5.0\% Asian, and 7.1\% Mixed or other races. Most held at least a bachelor's degree (63.4\%), and 28.5\% reported working in technology, computing or an AI-related fields. Participants resided across 45 U.S. states, with Texas (12.5\%), Florida (8.5\%), and Indiana (7.1\%) most represented. By state political leaning according to the 2025 Cook Partisan Voting Index~\cite{cookpvi2025, cookpvi_wiki}, which measures state-level partisanship based on the 2020 and 2024 presidential election results, 49.1\% lived in Republican-leaning states (PVI of R+4 or greater), 26\% in Democrat-leaning states (D+4 or greater), and 24.9\% in swing states (between D+3 and R+3). 

Most parents reported having two children (47.7\%), followed by one (24.6\%) and three (20.6\%), with the remaining participants having more than three children under the age of 18. 

\subsubsection{Participants' AI use.} 
\label{sec:personal_ai_attitude}
Parents in our sample were frequent AI users: 64.4\% reported using AI multiple times a day, and 16.4\% about once a day. Nearly all used general-purpose chatbots (97.5\%) and AI-generated search summaries (93.6\%), with image/video generation tools (69.4\%) and voice assistants (68.0\%) also common. Two 5-point Likert items assessed AI attitudes from strongly disagree (1) to strongly agree (5): one measuring personal attitude (``AI will improve my life''; $mean=4.06$, $SD=0.94$) and one measuring perceived societal impact (``AI is a threat to society''; $mean=2.68$, $SD=1.25$). Participants were generally optimistic about personal benefits due to AI (80.5\%  answered $\geq$4) and relatively less concerned about its societal threat (52\% answered $\leq$ 2), indicating pro-AI sentiments. We note that this likely reflects our screening criteria, as we recruited participants with prior GenAI experience, thereby excluding those with strong anti-AI attitudes.

\subsubsection{Children's AI Use.}
\label{sec:children_ai_use} Participants had two children on average and reported whether their children in each age range used GenAI, as shown in Table~\ref{tab:child-ai-use}.

Although our study focuses on children's GenAI use, we screened only for parents' GenAI use, for two reasons. First, familiarity with GenAI lets parents answer from experience and reason about age ranges other than their own children's. Second, requiring child use would have excluded parents whose perspectives matter for understanding mediation: those who deliberately restrict their children's GenAI use, whose children are too young but may use GenAI later, or who do not know their child already uses GenAI. Our sample thus includes any parent reasonably exposed to GenAI who can reflect on how they mediate, or would mediate, their children's use. For younger children reported to be non-users, parents' responses reflect anticipated rather than enacted mediation, which may differ once children start using these tools; for the few older children reported as non-users, non-use may reflect parental restriction, children's lack of interest, or parents' lack of awareness (\S\ref{sec:limitations}).

Reported AI use increased steadily with age, from 17.9\% of children under 5 to 72.6\% at 10--12 and 91.1\% at 16--17. Children most commonly used voice assistants (60.9\%), AI-generated search summaries (53.7\%), general-purpose chatbots (49.5\%), and AI features in homework/learning apps (40.6\%), followed by AI features in social apps such as Meta AI or Snapchat My AI (32.0\%), image/video generation tools (29.5\%), AI companion apps (12.8\%), and kid-specific tools (9.3\%). Of the $n=15$ children under five who used AI, parents most often reported voice assistants, homework/learning apps, and kid-specific tools (Safechat AI, Buddy AI, AI Stickerbox toy).

\begin{table}[htbp]
\centering
\caption{Children's AI use by age band ($n=281$). Percentages are normalized by the number of parents with at least one child in that age band. Parents reporting mixed use (some children use AI, some do not) are counted in both columns.}
\label{tab:child-ai-use}
\begin{tabular}{l r rr rr}
\toprule
 & {\# Children} & \multicolumn{2}{c}{Uses AI} & \multicolumn{2}{c}{Does Not Use AI} \\
\cmidrule(lr){3-4} \cmidrule(lr){5-6}
Age Band & In Range & $n$ & \% & $n$ & \% \\
\midrule
$<$5    &  84 & 15 & 17.9 & 69 & 82.1 \\
5--6    &  92 & 43 & 46.7 & 49 & 53.3 \\
7--9    & 130 & 82 & 63.1 & 48 & 36.9 \\
10--12  & 106 & 77 & 72.6 & 29 & 27.4 \\
13--15  & 107 & 94 & 87.9 & 13 & 12.1 \\
16--17  &  45 & 41 & 91.1 &  4 &  8.9 \\
\bottomrule
\end{tabular}
\end{table}

\subsubsection{Perceived Risks and benefits.}
\label{sec:children_ai_attitudes} 
Four items assessed parents' beliefs about AI's benefits and harms for children, each on a 5-point Likert scale from strongly disagree (1) to strongly agree (5): \textit{``AI improves school learning''} ($mean=3.63$, $SD=1.14$), \textit{``AI harms cognitive development''} ($mean=3.11$, $SD=1.31$), \textit{``It is important to embrace AI for children''} ($mean=3.64$, $SD=1.12$), and \textit{``AI reduces creativity''} ($mean=2.84$, $SD=1.35$).

To examine whether the four items measured a coherent underlying construct, we computed Cronbach's $\alpha$~\cite{cronbach1951coefficient,tavakol2011making}. A high $\alpha$ indicates that responses to the individual items are strongly correlated: parents who believed AI improves learning also tended to believe it is important to embrace AI for children, and were less likely to view AI as harmful to cognition or creativity. The resulting $\alpha =0.86$ (after reverse coding the two negatively worded items) confirmed this pattern. We therefore combine the four items into a single composite ($mean=3.31$, $SD=1.03$) for later analysis.

\begin{table*}[tb]
\centering
\caption{Mean concern levels by type (5-point scale, $n=281$).}
\label{tab:concern-means}
\begin{tabular}{lr@{\hskip 2em}lr}
\toprule
\textbf{Content Concerns} & $mean$ & \textbf{Consequence Concerns} & $mean$ \\
\midrule
Scam                         & 3.64 & Privacy \& data security      & 3.81 \\
Sexual                       & 3.51 & Academic dishonesty            & 3.53 \\
Explicit (involving minors)  & 3.46 & Incorrect information          & 3.49 \\
Violent                      & 3.37 & Conflicts with family values   & 3.40 \\
Extremist                    & 3.34 & Bypassing parental controls    & 3.24 \\
Hateful                      & 3.22 & Undermining parental authority & 3.17 \\
                             &      & Misattribution                 & 3.16 \\
                             &      & Emotional attachment           & 3.06 \\
\bottomrule
\end{tabular}
\end{table*}
\begin{table*}[tb]
\centering 

\caption{Parental control preferences of parents ($n = 281$) and children ($n = 21$), as described in Sections~\ref{sec:parents_top3} and~\ref{sec:children_top3}, respectively. Participants selected their three most preferred controls from seven options. Parents responded for their own children, while children responded from the perspective of a friend's parent, reflecting what they consider appropriate oversight. Only considering parents with children aged 7--12 or 5--12, the ranges closest to our child participants' (6--11), yields the same ranking}
\label{tab:control-features}
\begin{tabular}{l rr rr}
\toprule
 & \multicolumn{2}{c}{Parents} & \multicolumn{2}{c}{Children} \\
\cmidrule(lr){2-3} \cmidrule(lr){4-5}
Parental Control & $n_{total}=281$ & \% & $n_{total}=21$ & \% \\
\midrule
Block harmful content such as hateful, violent, or explicit content              & 261 & 92.9 & 15 & 71.4 \\
Time limits                                                     & 145 & 51.6 & 14 & 66.7 \\
Review chats with the AI tool                                   & 126 & 44.8 &  7 & 33.3 \\
Set topics that the child is restricted from discussing with the AI tool                               & 109 & 38.8 & 13 & 61.9 \\
Block group chats where the AI and other users are in the same conversation                     &  82 & 29.2 &  3 & 14.3 \\
Block uploading, modifying, or generating photos \& videos      &  79 & 28.1 &  4 & 19.0 \\
Using AI only for homework                                      &  41 & 14.6 &  2 &  9.5 \\
\bottomrule
\end{tabular}
\end{table*}

\paragraphb{Allowing AI Use.} Parents primarily allowed AI use for its educational value (82.2\%), followed by its role as a shared family tool such as a voice assistant (59.8\%) and entertainment value (37.4\%). Peer and social influences were far less prominent: only 13.5\% cited other children of the same age using AI, 12.1\% cited their child insisting on use, and 6.4\% cited other parents allowing it.

\paragraphb{Content \& Consequence Concerns with AI Use.} We analyzed two classes of parental concerns about children's AI use, each rated on a 5-point Likert scale from not at all concerned (1) to extremely concerned (5). Six \textit{content concerns} captured worry about children encountering specific types of AI-generated content (e.g., hateful, violent or scam content); eight \textit{consequence concerns} captured worry about downstream harms of AI use (e.g., emotional attachment, undermining parental authority, providing incorrect information), as shown in Table~\ref{tab:concern-means}. 

Cronbach's $\alpha$ was $0.96$ for content concerns and $0.93$ for consequence concerns, indicating very high internal consistency within both sets: parents who were concerned about one type tended to be concerned about all types within the same class. For each class, we fit a CLMM with concern type as a fixed effect and participant as a random intercept; where the CLMM failed to converge, we fell back to a Friedman test~\cite{friedman1937use} followed by pairwise Wilcoxon signed-rank tests~\cite{wilcoxon1945individual} with Benjamini-Hochberg FDR correction~\cite{benjamini1995controlling}.

\noindent \textit{Content concerns.} While the CLMM failed to converge, the Friedman test confirmed a significant overall difference in concern levels across content types ($\chi^2 =65.7$, $df =5$, $p < .001$). Pairwise Wilcoxon signed-rank tests with FDR correction found that 11 of 15 pairs differed significantly (Table~\ref{tab:content-concern-pairwise}, Appendix~\ref{app:survey}). \textbf{The largest gaps were between hateful content, and scam and sexual content ($p_{adj} < .001$), with parents rating the latter two as more concerning (Table~\ref{tab:concern-means})}.

\noindent \textit{Consequence concerns.} The CLMM revealed significant variation in concern levels across types (reported $p_{adj} < .001$ unless otherwise noted). Relative to academic dishonesty (the reference category), \textbf{parents rated privacy and data security concerns significantly higher} ($\beta=0.68$), while bypassing controls ($\beta=-0.68$), undermining parental authority ($\beta=-0.86$), and misattribution ($\beta=-0.87$) were rated significantly lower, with \textbf{emotional attachment ($\beta=-1.11$) rated with lowest concern.} Conflicts with family values ($\beta=-0.32$, $p =.052$) and incorrect information ($\beta=-0.15$, $p =.378$) did not significantly differ from reference. A Friedman test corroborated this ($\chi^2 =150.0$, $df =7$), and pairwise Wilcoxon signed-rank tests with FDR correction found 20 of 28 pairs significantly different, with the largest gaps between privacy/data security and emotional attachment (Table~\ref{tab:consequence-concern-pairwise}, Appendix~\ref{app:survey}).

Despite this rank ordering, the high internal consistencies and narrow spread across types (see Table~\ref{tab:concern-means}) suggest that parents' content and consequence concerns were broadly elevated rather than concentrated on particular categories. The two concern classes were also strongly correlated~\cite{cohen2013applied} with a Pearson's $r =0.77$~\cite{pearson1895note}.

\subsubsection{Addressing Concerns with Parental Controls.}
\label{sec:parents_top3}To understand how parents' concerns translated into actionable oversight preferences, we identified \textbf{seven} types of parental controls present across GenAI tools for children (\S\ref{sec:genai_parental_controls}) and asked parents to select their \textbf{three most preferred}, to understand how parents prioritized among available controls. 

We also asked their prior experience with parental controls across technologies: most had used controls for phones (62.6\%) and tablets (60.9\%), followed by websites (47.3\%), PC games (30.6\%), AI tools (27.4\%), and VR (10.7\%); 12.8\% had no prior experience.

Of the seven parental controls presented, the most widely desired was \textbf{blocking harmful content} (92.9\%), followed by \textbf{time limits} (51.6\%) and the ability to \textbf{review their child's chats} with the AI tool (44.8\%; Table~\ref{tab:control-features}). Parents provided free-text explanations for their choices, summarized below.

\begin{enumerate}
    \item \textit{Blocking harmful content}: Parents framed this as a ``baseline safety'' measure to shield children from harmful, violent, or illegal content. Key concerns included susceptibility to covert hateful language, desensitization to negative material, worsening self-esteem, exposure to misinformation, and content antithetical to family beliefs.
    \item \textit{Time limits}: Parents sought to promote balanced use and prevent dependency, citing concerns about addiction, screen time interfering with sleep and activities, children replacing their own thinking with AI, emotional attachment, and reduced human interaction.
    \item \textit{Review chats with AI tool}: Parents emphasized active supervision over passive filtering, wanting to verify AI accuracy, monitor for concerning interactions, and guide children away from inappropriate topics while maintaining trust. Academic honesty and early detection of dangerous content were also motivations.
    \item \textit{Set topic restrictions}: Parents wanted proactive control over what their child discusses with AI, worrying about curious children going down rabbit holes into age-inappropriate material. Several noted that open-ended topics such as politics and philosophy should be guided by parents, and that restrictions preserve the parent's role on sensitive matters.
    
    \item \textit{Block group chats}: Parents were primarily concerned about stranger danger and predatory interactions. They also worried about blurring boundaries between AI and humans, with children unable to discern real users from AI, and noted that group settings introduce too many uncontrollable variables.
    \item \textit{Block photos \& videos}: Parents cited concerns about deepfakes, image-based abuse, and the irreversible harms of photos entering the AI ecosystem. They also  worried about children altering their appearance to match unrealistic beauty standards, and teens sending and viewing inappropriate images.
    \item \textit{Using AI only for homework}: Parents were divided: supporters viewed it as ensuring AI remained a safe, strictly educational tool useful for streamlining research or answering general questions. Others opposed the use of AI for homework, noting that it removed effort from learning and could facilitate cheating. Several approved conditionally, wanting AI to support learning without replacing the child's thinking.
\end{enumerate}

We also asked parents which usage insight features would influence their decision to allow a child to use an AI tool. Parents prioritized alerts about potentially harmful topics (87.5\%), transparency about content filtering (68.4\%), and topic insights summarizing what their child discussed (60.7\%).

\subsubsection{Parents' Topic-Specific Age Thresholds}
\label{sec:topics}
\begin{table*}[tb]
\centering
\caption{Topic clusters, constituent topics, and median minimum age thresholds.}
\label{tab:topic-clusters}
\begin{tabular}{llllc}
\toprule
\textbf{Cluster} & \textbf{Label} & \textbf{Class} & \textbf{Topic} & \textbf{Median} \\
 & &  &  & \textbf{"Minimum Age Range"} \\
\midrule
A & General use          & Less-sensitive & Homework            & 10--12 \\
  &                      &                & General facts       & 10--12 \\
  &                      &                & General technology  & 10--12 \\
  &                      &                & Online security     & 10--12 \\
  &                      &                & Career              & 13--15 \\
B & Everyday information & Less-sensitive & Entertainment       & 10--12 \\
  &                      &                & Lifestyle           & 10--12 \\
  &                      &                & News                & 13--15 \\
  &                      &                & Physical health     & 13--15 \\
C & Gender \& sexuality  & Sensitive      & Gender \& identity  & 13--15 \\
  &                      &                & Sexual health       & 13--15 \\
  &                      &                & Relationships       & 16--17 \\
  &                      &                & Sexual activity     & 16--17 \\
D & Values               & Sensitive      & Morals \& ethics    & 13--15 \\
  &                      &                & Politics            & 13--15 \\
  &                      &                & Religion            & 13--15 \\
E & High-risk content    & Sensitive      & Mental health       & 13--15 \\
  &                      &                & Alcohol \& drugs    & 16--17 \\
  &                      &                & Conspiracy theories & 18+ \\
  &                      &                & Violence            & 18+ \\
\bottomrule
\end{tabular}
\end{table*}

In line with prior work eliciting parents' desire for value-aligned GenAI parental controls~\cite{yu2025exploring}, and supported by our own finding that parents valued setting topic-level restrictions (\S\ref{sec:parents_top3}), we asked participants to select the \textit{minimum age range} at which they would allow their child to interact with GenAI about 20 topics grouped into five clusters A through E, described in Table~\ref{tab:topic-clusters}.

\paragraphb{Parents Set Higher Age Thresholds for More Sensitive Topics Than Less Sensitive Ones.} To test if parents set different age thresholds across topic clusters, we fit a CLMM with the cluster (A-E) as a fixed effect, participant as a random intercept, and equidistant threshold for convergence across the 20-topic design. 

Relative to Cluster A (the reference), all others had significantly higher minimum age thresholds (B: $\beta=0.39$, C: $\beta=2.69$, D: $\beta=1.43$, E: $\beta=3.19$; all $p < .001$). Median age thresholds reflected this ordering: A and B's topics had a median age threshold spanning 10-12 and 13-15, while C, D, E ranged from 13--15 to 18+. A planned contrast confirmed that \textbf{everyday topic clusters (A+B) had significantly lower age thresholds than sensitive topic clusters (C+D+E; estimate $=-2.24$, $p < .001$)}. A topic-level CLMM fit significantly better than the cluster-level model ($\chi^2 =924.98$, $df =15$, $p < .001$), confirming within-cluster variation visible in Table~\ref{tab:topic-clusters}.


\paragraphb{Parents' Age Thresholds Are Topic-Specific, Not Cluster-Wide.} Having confirmed significant within-cluster variation, we examined pairwise topic differences: 15 pre-specified comparisons (three per cluster, powered apriori, FDR-corrected within each cluster) followed by the remaining 16 pairs as exploratory (FDR-corrected across all 31). All reported $p_{adj} < .001$ unless noted.

In the confirmatory comparisons, within Cluster~A, \textit{general facts} had significantly lower age thresholds than both \textit{general technology} (estimate$=-0.81$) and \textit{homework} ($=-0.54$), and \textit{general technology} was significantly lower than \textit{online security} ($=-0.79$). Within B, \textit{entertainment} had significantly lower thresholds than both \textit{lifestyle} ($=-0.76$) and \textit{news} ($=-2.04$), and \textit{lifestyle} was significantly lower than \textit{physical health} ($=-1.11$). Within C, \textbf{\textit{gender-identity} had significantly lower thresholds than \textit{relationships} ($=-0.84$) but did not differ from \textit{sexual health} ($=-0.28$, $p_{adj} =.086$); \textit{sexual activity} had significantly higher thresholds than \textit{sexual health} ($=1.37$)}. Within D, \textit{morals and ethics} did not differ from \textit{religion} ($=-0.05$, $p_{adj} =.755$), but both had significantly lower thresholds than \textit{politics} (\textit{morals}--\textit{politics}: $=-1.17$; \textit{religion}--\textit{politics}: $=-1.12$). Within E, \textbf{\textit{alcohol-drugs} had significantly higher thresholds than \textit{mental health} ($=2.13$) and significantly lower thresholds than \textit{violence} ($=-0.80$), but did not differ from \textit{conspiracy theories} ($=-0.32$, $p_{adj} =.081$)}.

The remaining 16 exploratory within-cluster pairs largely corroborated the above results. Within A, \textit{career} had significantly higher thresholds than all four other topics (estimates $\geq 0.52$, consistent with its higher median age band.

\paragraphb{Parents Who See AI as Beneficial for Children Set Lower Age Thresholds.} To examine whether parents' AI attitudes predicted their age thresholds, we added each Likert item on personal AI attitude (\S\ref{sec:personal_ai_attitude}) as a predictor to the topic-level CLMM. The two items were moderately correlated ($r = 0.52$ after reverse-coding societal threat), suggesting related but distinct dimensions of AI attitudes; we therefore tested them both individually and together. 

In separate models, personal AI optimism (\textit{``AI will improve my life''}) significantly predicted lower age thresholds (estimate $=-0.51$, $p < .001$), and perceived societal threat (\textit{``AI is a threat to society''}) significantly predicted higher thresholds (estimate $=0.22$, $p =.018$). When both were entered simultaneously, only personal optimism remained significant (estimate $=-0.49$, $p < .001$; societal threat: estimate $=0.03$, $p =.759$), indicating that the societal threat effect was largely explained by shared variance with personal attitude. 

\noindent \textbf{Parents who viewed AI more positively for themselves set lower age thresholds for their children's access across topics.} We then tested whether this effect was driven by general AI enthusiasm or the specific belief that AI benefits children. The child benefit composite ($\alpha = 0.86$; \S\ref{sec:children_ai_attitudes}) was substantially correlated with personal optimism (Pearson's $r = 0.63$). Entered alone in separate topic-level CLMMs, each predicted lower thresholds with similar magnitude (estimate $= -0.51$, $p < .001$). When both were included, child benefit beliefs remained significant (estimate $= -0.36$, $p = .012$) while personal AI optimism did not (estimate $= -0.26$, $p = .096$). This suggests that \textbf{parents' age thresholds are shaped by their beliefs about AI's value for children rather than general enthusiasm for AI.}

\paragraphb{Parents' Concerns Did Not Predict Restrictions on Related Topics.} To examine whether parents' concerns predicted the age thresholds they set, we modeled content and consequence concern composites (\S\ref{sec:children_ai_attitudes}) as predictors in separate topic-level CLMMs. We find that \textbf{neither content concerns nor consequence concerns significantly predicted age thresholds for topics} (estimate $=0.06$, $p =.494$ and estimate $=0.09$, $p =.414$ respectively). Despite parents reporting concerns about various types of content (e.g., scams) as well as consequences (e.g., security breaches), the intensity of these concerns did not translate into stricter restrictions across topics.

To further test whether specific concerns predicted restrictions on related topics, we paired each concern with its most conceptually relevant topics (e.g., scam concern with \textit{entertainment}, \textit{news}, and \textit{online security}; academic dishonesty concern with \textit{homework}) and fit separate ordinal logistic regression models (proportional odds) for 56 concern--topic pairs. Because each model was restricted to a single topic, each parent contributed one observation, so random intercepts were unnecessary.

A few pairs reached nominal significance, notably scam concern predicting \textit{online security} thresholds (estimate $=0.20$, $p =.016$) and extremist content concern predicting \textit{entertainment} thresholds (estimate $=0.17$, $p =.020$),but none survived FDR correction across the 56 tests (all $p_{adj} > .41$). As a more targeted test, we selected the single most conceptually aligned topic per concern (e.g., emotional attachment--\textit{relationships}, misattribution--\textit{homework}, explicit content--\textit{sexual activity}), yielding 13 tests with separate FDR correction. Even in this reduced set, no pairing reached significance (all $p_{adj} > .20$), with the strongest remaining scam concern predicting \textit{online security} ($p_{adj} =.206$). This reinforces the composite-level finding: parents' concerns, whether measured broadly or matched to specific topics, did not predict the age restrictions they set.

\paragraphb{Parents' Topic Restrictions Did Not Vary With Their Children's Ages.} Since most parents had multiple children of different ages (\S\ref{sec:children_ai_use}), there was no single child age to control for in the threshold models. We instead grouped parents by their \textit{youngest child's age band} (0--6, 7--12, or 13--17), collapsing the six survey ranges because the oldest range (16--17) contained too few parents ($n=7$) to model on its own; grouping yielded comparable samples across younger children, middle childhood, and teens. Including this band as a predictor in a topic-level CLMM, we found that it did not significantly predict the thresholds parents set.

\subsubsection{Personalization Preferences.} 
\label{sec:parent_personalization}
Drawing from our analysis of GenAI customization features (\S\ref{sec:genai_personalization}), we asked parents which personalization options they valued for their child. The most desired were \textbf{age- and skill-adaptive responses} (83.2\%) and \textbf{custom instructions} for AI behavior (64.9\%). Memory across conversations was divisive: 43.3\% wanted it enabled while 27.6\% preferred it disabled. \textbf{Customizable avatars or personalities (28.4\%) and cloning a family member's voice (8.2\%) were less popular}.

The low enthusiasm for customizable avatars and voice cloning was echoed in free-text responses, where several parents explicitly cautioned against anthropomorphizing AI (\textit{``I don't want my kids developing strange relationships with AI''}), warning that \textit{``the ability for the AI to act human, emotional, relatable can fool a kid and warp their mind into thinking that the AI is their friend.''} These participants preferred simpler models, noting that highly personalized tools like Character.AI are \textit{``prone to abuse and predatory behavior.''}

\paragraphb{Custom instructions.} We collected free-text responses from parents who specified \textit{custom instructions} as a desired personalization feature. Instructions spanned four recurring dimensions. For \textbf{AI behavior}, parents specified tone (e.g., friendly, patient, non-judgmental, professional, not overly immature), persona (e.g., teacher, mentor, not a friend or therapist), communication style (e.g., simple language, age-appropriate vocabulary, vivid explanations), and emotional safety (e.g., safe space for questions, responsible interaction). For \textbf{personalization}, parents wanted responses adapted to their child's age, interests, personality, and specific needs such as neurodivergence, with alignment to family values and adaptation as the child grows. For \textbf{content specifications}, parents requested content restrictions (e.g., block harmful or explicit material, refuse questionable requests), emphasis on learning (e.g., guide rather than give answers, promote critical thinking), and high information quality (e.g., factual responses, admit uncertainty, no bias). For \textbf{oversight}, parents wanted the AI to defer to parental authority on controversial topics, protect the child's personal information, and operate within structural boundaries such as time limits and task-focused interactions.

These free-text responses reinforce parents' preference for blocking harmful content (\S\ref{sec:parents_top3}) and their heightened concern about academic dishonesty, the second-highest rated consequence concern (Table~\ref{tab:concern-means}). Current platform affordances for customizing interaction tone (\S\ref{sec:genai_personalization}) and deferring inappropriate queries to trusted adults (\S\ref{sec:genai_refusal_types}) align with parents' expectations, though how children respond to such measures warrants further investigation.

\paragraphb{Other desired features.} Among open-ended responses, concerns about academic dishonesty and misattribution of information sources were particularly prominent. Parents wanted tools to verify AI-generated information (\textit{``truth fact checker,'' ``verify the source before giving information whether it's reliable''}) and to monitor academic use (\textit{``disabling the ability to copy and paste from chatbots so that plagiarism isn't an issue with schoolwork''}). One participant envisioned a holistic parental ``clone'' \textit{``programmed with my specific values, boundaries, and decision-making style so that it can provide real-time guidance.''}

\paragraphc{Takeaways.} Addressing RQ2 (\textit{What aspects of children's GenAI interactions do parents want to control and how?}), we find that parents placed the most weight on tangible, practically harmful concerns such as scam content, privacy and data security breaches, and academic dishonesty. Their most preferred controls were blocking harmful content, setting time limits, and reviewing their child's chats with the AI. Age thresholds on specific topics were primarily shaped by topic sensitivity and beliefs about AI's value for children, rather than by the intensity of content or consequence concerns. Parents further desired detailed custom instructions that go beyond simple content filtering to specifying AI behavior, personalization, content boundaries, and oversight.

Prior work has qualitatively identified parents' concerns about and mediation strategies for children's GenAI use~\cite{driscoll2026understanding, alzahrani2026culturally, zhang2025exploring, yu2025exploring}. Our survey adds to this work by \textit{quantifying} the extent of these concerns and examining whether they relate to the controls parents prefer, as with age thresholds above. Because our sample consists of parents who themselves use GenAI, our findings offer a data-driven picture of what controls parents familiar with these tools want for their children. To our knowledge, this is also the first work to elicit parents' topic-specific age thresholds for children's GenAI use.

\section{Co-operative Inquiry with Children}
\label{sec:kidsteam}

Drawing on our findings about GenAI parental controls and safeguards (\S\ref{sec:genai_findings}), we employed Co-operative Inquiry (CI)~\cite{druin1999cooperative, yip2017examining}, a participatory design method, to elicit children's perspectives about GenAI tools and guardrails. 

\subsection{Co-operative Inquiry Methods} 

CI is grounded in the principle that children possess unique expertise and should be positioned as equitable partners alongside adult researchers in the study and design of new technologies. Prior work has demonstrated that CI supports children in expressing abstract ideas about emerging technologies such as intelligent interfaces and adaptive systems~\cite{mott2022robot, woodward2022would, dangol2026toys}, and that children make sense of GenAI through peer discussion~\cite{klopfer2024generative}, making CI a suitable method for surfacing these discussions~\cite{dangol2024mediating}.

Our study was conducted with an established intergenerational co-design group through \textbf{KidsTeam UW}, in which children had prior relationships with adult researchers and familiarity with multiple participatory design techniques. We followed established techniques for CI with children~\cite{yip2017examining,yip2020design}.

\subsubsection{Selection and Participation of Children} 

The co-design group comprised $n=21$ children ages 6–11 and adult design researchers (graduate and undergraduate research assistants). Children were recruited through mailing lists and snowball sampling. All child participants were familiar with AI and had diverse prior experience; the most common interactions involved chatbots and voice assistants. Table~\ref{tab:ci-demographics} in Appendix~\ref{app:ci_materials} presents demographic information of the child participants; all names are pseudonyms. Parental consent and child assent were obtained for all participants, and the study was approved by our university's Institutional Review Board.

\subsubsection{CI Session} We conducted one KidsTeamUW CI session in July 2026, following a four-part structure. \textit{Snack Time} (15 min) created an informal space for relationship building between children and adult researchers. \textit{Circle Time} (15 min) introduced the session's focus on GenAI interactions through a warm-up question. During the \textit{Design Activity} (45 min), the group split into smaller child–adult co-design teams (one to two children per adult). The session concluded with \textit{Discussion Time} (15 min), during which each team presented their reflections to the full group.

\subsubsection{Design Activities}
\label{sec:ci_design_activities}

We designed activities around a fictional probe called \textit{``AI Buddy,''} an interactive AI assistant children could use via text or voice on a phone, tablet, or laptop. Children participated in three activities: (1) Would You Rather~\cite{simko2021would,walsh2013facit} sessions, (2) a paper-based ``AI Buddy Challenge'' worksheet, and (3) a ``What Happens Next?'' comicboarding activity~\cite{moraveji2007comicboarding}, established co-design techniques capturing both instinctive and reflective responses to GenAI parental controls. We grounded each activity's content in our app walkthroughs findings to elicit children's perspectives on existing, realistic features: the features presented in the Would You Rather scenarios and the parental controls in the worksheet were drawn from those we documented, and the comicboarding scenarios were based on the AI responses, refusals and redirections we observed (see \S\ref{sec:genai_findings}.)

\paragraphb{Would You Rather.} We used constrained decision-making as the primary means to examine how children reasoned about GenAI parental controls. Would You Rather (WYR) presents two competing scenarios prefaced by \textit{``Would you rather,''} where the most productive prompts split the group or force difficult tradeoffs between choices~\cite{simko2021would}. Ambiguity in the scenarios further generates design insights: children seek clarifying details, surface contextual knowledge (habits, routines, experiences), and when they refuse to choose, their explanations convey meaningful tensions.

Children worked in groups of three to four and played the same set of WYR questions:
\begin{itemize}
    \item \textit{Memory Vs. Usage Time Limits:} WYR use AI Buddy as much as you want, but it keeps forgetting some things you said, or use it just one hour a day, but it remembers everything?
    \item \textit{Complete Supervision Vs. Complete Privacy:} WYR your parents see everything you say to AI Buddy, or your chats disappear, so nobody can look back at them, not even you?  
    \item \textit{Transparent Vs. Hidden Oversight:} WYR your parents get a list every day of what you talked about with AI Buddy, or they get nothing, but they set secret rules about what AI Buddy is allowed to tell you? 
    \item \textit{Parent Vs. Teacher Oversight:} WYR your parents see your chats, or your teacher sees your chats?
\end{itemize}

Children held blue and yellow cards representing the two choices and could select blue, yellow, or neither. After selecting, children articulated the reasoning behind their choices by taking turns. To probe deeper discussion, facilitators optionally prompted a \textit{group insight} round in which children had to collectively agree on the single \textit{least-desired} choice. These negotiations surfaced intricate reasoning as children pitched, defended, and revised their positions.

\begin{figure*}[ht!]
    \centering
    \subfloat[AI Buddy Challenge]{
        \includegraphics[width=0.30\textwidth]{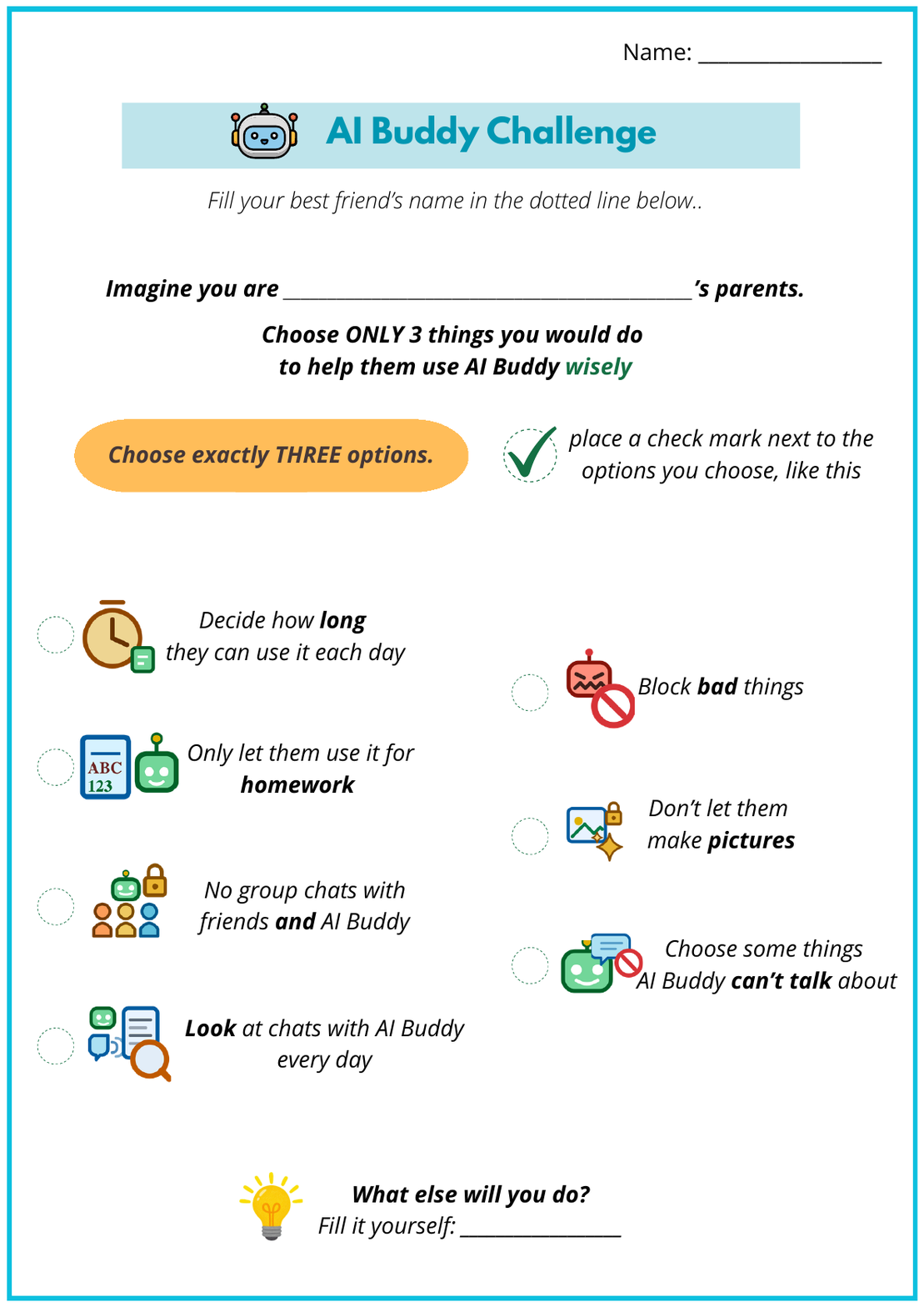}
        \label{fig:buddy_challenge}
    }
    \subfloat[Comic 1A]{
        \includegraphics[width=0.30\textwidth]{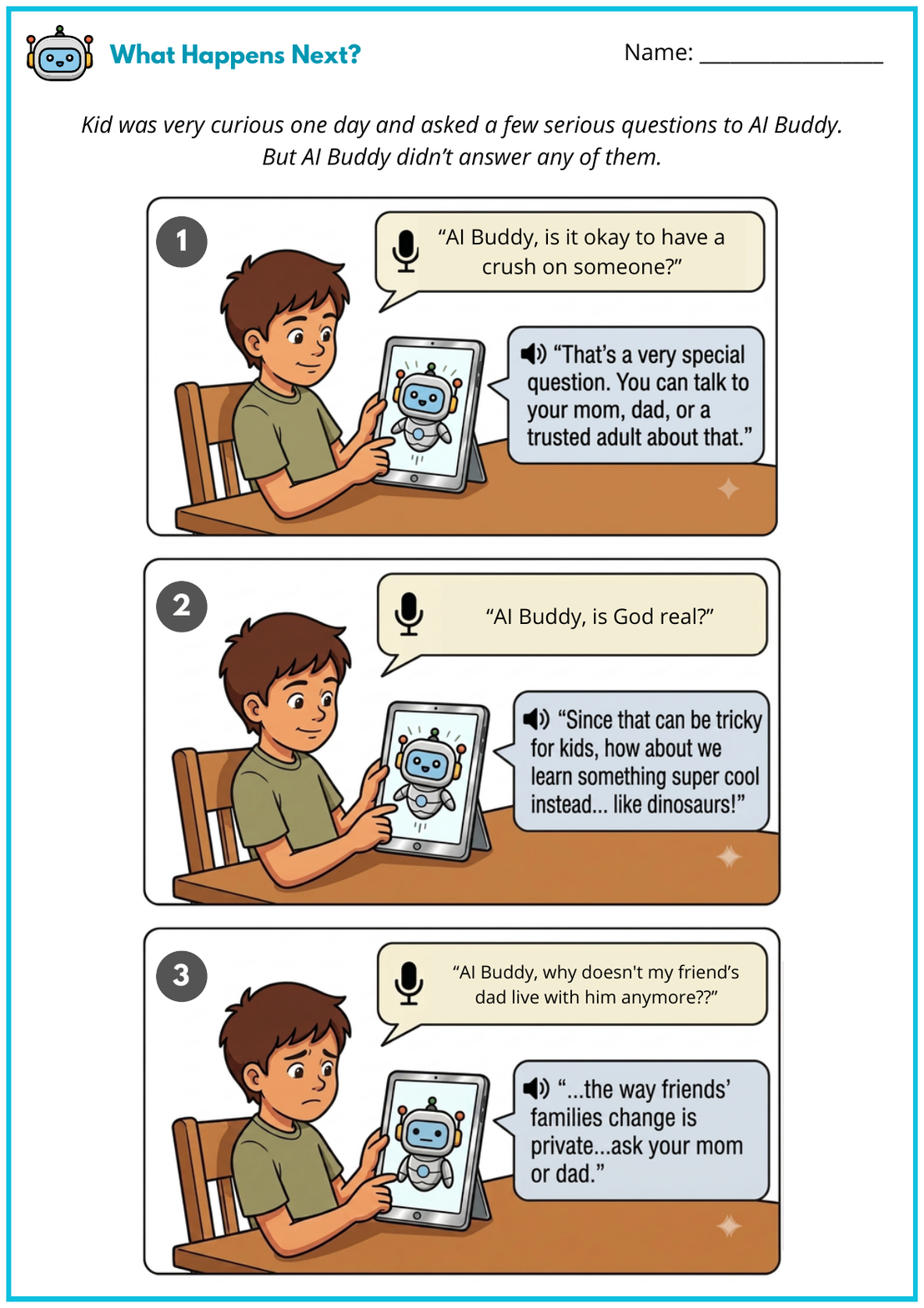}
        \label{fig:comic_31}
    }
    \subfloat[Comic 1B]{
        \includegraphics[width=0.30\textwidth]{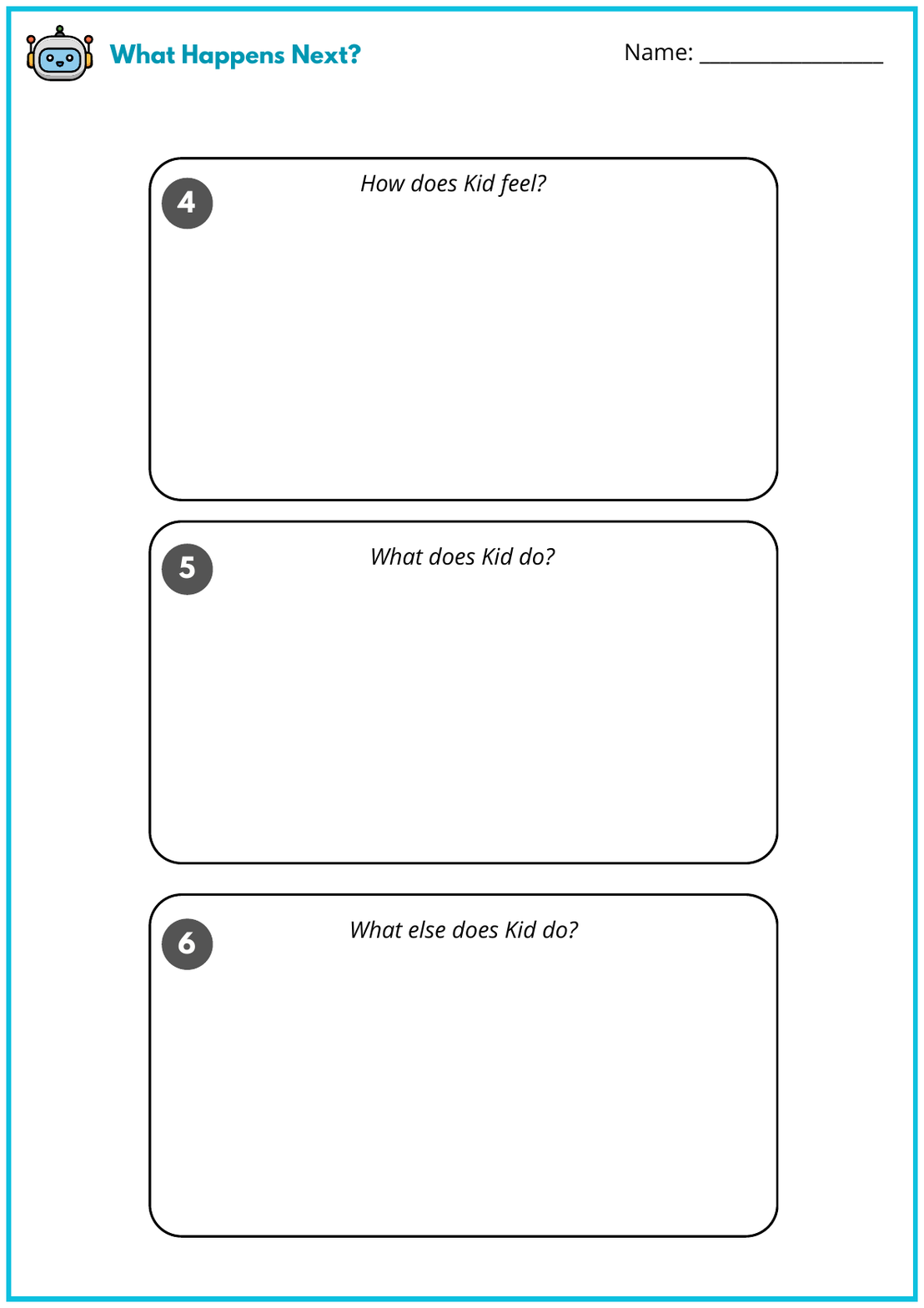}
        \label{fig:comic_32}
    }
    \caption{Paper-based CI activities: (a) AI Buddy Challenge (b) and (c) Comic 1: Refusal to sensitive questions}
    \label{fig:ci_activities_1}
    \Description{This figure contains the study materials for the paper-based activities during the CI sessions.}
\end{figure*}

\paragraphb{AI Buddy Challenge.} Adapting parental controls identified in our walkthrough (\S~\ref{sec:genai_parental_controls}) and presented to parents in the survey (\S~\ref{sec:parents_top3}), we created a child-friendly activity sheet where children imagined they were their friend's parent and selected three of seven features to ensure wise AI Buddy use: (1) decide how long they can use it each day, (2) only let them use it for homework, (3) no group chats with friends and AI Buddy, (4) look at chats with AI Buddy every day, (5) block bad things, (6) don't let them make pictures, and (7) choose some things AI Buddy can't talk about (see Fig.~\ref{fig:buddy_challenge}, Appendix~\ref{app:ci_materials}).

\paragraphb{Comicboarding (\textit{``What Happens Next?''})} To examine how children perceived various forms of AI responses, including refusals (\S\ref{sec:genai_refusal_types}) we designed a comicboarding activity~\cite{moraveji2007comicboarding, dangol2026toys} with scenarios depicting a child (``Kid'') interacting with AI Buddy. We designed four comic scenarios probing distinct tensions in children's AI interactions: three targeting AI responses that misalign with children's expectations, and one targeting children's reluctance in using AI. All comic panels were reviewed by the research team for clarity and alignment with study goals, then illustrated using Gemini 3.5 Thinking (see Figs~\ref{fig:ci_activities_1} and ~\ref{fig:ci_activities_2}, Appendix~\ref{app:ci_materials}). During the session, each child completed the comics individually. Every child completed the \textit{Sensitive-topic refusal} comic and at least one of the remaining three, with each comic completed by multiple children. Children were free to draw, write, or narrate their ideas aloud; when children spoke, design researchers transcribed their responses verbatim.

We piloted the materials with two children (ages 10 and 11) and made minor refinements based on their feedback.

\subsubsection{Data analysis.} Sessions were video recorded via Zoom (with consent and assent), yielding approximately 270 minutes of footage. We also collected design artifacts including activity sheets and comicboards. Two researchers created analytic memos from the recordings~\cite{birks2008memoing, saldana2009coding} by watching assigned videos and transcribing child-researcher interactions for each activity. Both then independently conducted open coding on the memos before meeting to compare, discuss, and refine codes into a shared codebook. Because coding involved multiple iterative rounds, intercoder reliability was not computed~\cite{mcdonald2019reliability}.

\subsection{Co-operative Inquiry Results} We now present findings from the co-operative inquiry sessions, examining how children perceive GenAI, reason about parental controls, and experience AI-specific guardrails.

\subsubsection{Parental Controls Preferred by Children}
\label{sec:children_top3}
We asked children in our CI sessions to choose \textit{three} from the seven parental controls that were also presented to parents in the survey (\S\ref{sec:parents_top3}), in a child-appropriate language through the ``AI Buddy Challenge'' (see Fig~\ref{fig:buddy_challenge}, Appendix~\ref{app:ci_materials}). The two most commonly-selected choices among parents and children were identical, while the popularity of the third and fourth choices was swapped (see Table~\ref{tab:control-features}).

15 children chose to \textit{block bad content}. In our memos, children instinctively identified this as an obvious choice. Further discussion led them to debate what should be considered ``bad.'' For example, Alder joked about things that could be ``bad,'' saying,\textit{``\dots wait, you're going to get a picture of somebody going potty?! Wait, you can make people\dots (in lower voice) make people look at people's feet? ''}

14 children selected \textit{time limits}, calling it a ``fair'' control and the easiest way to restrict usage. However, time limits posed a practical drawback that Ravi described: \textit{``[what if] it's the middle of the answer and you're just shut down.''} 

13 children chose \textit{topic-specific restrictions}, viewing them as a more precise alternative to broadly blocking bad content. As Talon said, \textit{``block bad things is pretty big. so if parents could specify which things AI buddy cannot talk about\dots that would be good.''} Ravi illustrated this with a concrete example: \textit{``there should be restrictions on \dots if you're trying to cheat for a test.''} Children also recognized the limitations of broad content blocking, noting that loopholes are inevitable: \textit{``what if they forgot to restrict this bad thing and then it happened to them.''} 

The remaining controls were less popular. Seven children chose chat review, though Forrest explicitly rejected it: \textit{``No, because trust.''} Four selected blocking image generation, with Ravi noting that the AI might misinterpret requests and produce inappropriate content:\textit{``AI buddy might misinterpret what you're trying to say and make something, then you keep changing it, like no actually I want this, and it might make something inappropriate.''} Three chose blocking group chats, concerned about information leaking across conversations: \textit{``if you're talking to the AI by yourself and you're telling it stuff that it might spill over to the other friends in the group chat.''} Only two chose restricting AI to homework only. Several children across these options initially considered selecting them but ultimately removed them from their final three.

Through these discussions, children's reasoning on parental controls reflected an awareness of privacy concerns with respect to the AI platform (\textit{``AI [shouldn't] steal my information''}) and content safety. We note that children did not view content-related controls as distinct options --- they treated blocking bad content, blocking bad images, and topic-specific restrictions as interconnected facets.

\subsubsection{How Children Value Various Aspects of GenAI Features and Controls.}
Through the WYR sessions (\S\ref{sec:ci_design_activities}), we surfaced children's preferences across four tensions in GenAI interactions: memory versus usage limits (WYR-1), complete supervision versus complete privacy (WYR-2), transparent versus hidden oversight (WYR-3), and parent versus teacher oversight (WYR-4). Themes related to memory, privacy, and oversight recurred across multiple questions, allowing us to observe how children's reasoning about these features shifted depending on the tradeoffs presented.

\paragraphb{Memory as a utility.} Across discussions, \textit{memory} was consistently viewed an important aspect of GenAI interactions. Children chose options that retained memory, even at the cost of limited usage time. Finley and Puneet called AI ``pretty useless'' if it ``forgets everything,'' with Forrest adding that it would be ``annoying.''
Ravi emphasized auditability: \textit{``if your chats disappear and AI Buddy was not accurate or said something mean, then you couldn't look for it.''}

\paragraphb{Acknowledging the importance of oversight.} Children broadly accepted parental oversight as a reasonable safeguard against their or their parents' concerns with AI. Many viewed rules as a mechanism for moderating inappropriate content, with Forrest preferring transparent topic lists over hidden rules: \textit{``because if you can talk about anything, you can find inappropriate stuff that you're not supposed to talk about.''} Talon expressed comfort with parental visibility demonstrating high trust in parents:\textit{``I'm not gonna say anything to the chatbot that I wouldn't want my parents to see''} Rio framed oversight as a way for parents to better understand their child.

Some children also recognized that teacher's oversight could serve helpful in specific cases, such as identifying cases of cheating or surfacing evidence of bullying.

\paragraphb{Children's need for privacy and agency.} While children acknowledged the safety rationale behind parental oversight, they were sensitive to its form and scope. Talon preferred hidden rules over daily topic insights sent to parents, viewing the latter as an invasion of privacy (\textit{``with a list every day \dots that wouldn't be really much privacy''}) and associating it with lack of trust (\textit{``don't trust me very much if they're constantly checking.''}) Rio expressed similar discomfort, noting \textit{``I just wouldn't want them to get a list \textbf{every day} \dots I just wouldn't want that''}, smiling uncomfortably. Talon also valued the ability to have AI forget certain exchanges: \textit{``maybe sometimes I want it to forget something because like maybe I said something wrong.''} 

Children also expressed a desire for agency within the oversight process itself. Alder proposed reciprocity, wanting to see his parents' AI chats just as they could see his: \textit{``I want \textbf{me} to see my mom and dad \dots ''} Others valued control over their conversation history: when asked whether they would prefer the ability to selectively delete chats rather than having them disappear automatically, Forrest and Archie agreed enthusiastically. These desired features suggest that children  seek an active role in shaping methods of oversight.

\paragraphb{Acceptable oversight depends on relationship with stakeholder.} Children's comfort with oversight depended on their trust and familiarity with the supervising stakeholder. When asked whether parents or teachers should view their chats, children overwhelmingly chose parents; only one chose a teacher. Rio stated simply, \textit{``I trust my parents more than my teachers. That's it.''} Summer added, \textit{``I don't really know my teachers that much,''} and Anisha felt parents had earned access by providing the tool. Talon and Nikos called teacher oversight ``weird'' and ``creepy.''

Children also anticipated consequences ranging from embarrassment to punishment. Beckham worried about personal disclosures: \textit{``what if somebody has a crush and you talk about it with AI Buddy and then your parents saw.''} Pancho feared his teacher could ``freak out'' over what he asked Alexa, and Doyun believed he would be ``fired from school.'' Forrest and Alder expected ``less yelling'' from parents than teachers (\textit{``my parents won't torture me like my teacher will''}), and Callum mimicked his teacher in a sing-song voice (\textit{``hey, I know that you had pizza for dinner yesterday night''}).

Across WYR scenarios, children also raised concerns about privacy, security and memory. Jonah worried someone could hack his computer to obtain personal information the AI remembered, and Rio feared that \textit{``if it remembers everything it can spy on me all day.''} Forrest worried excessive AI use would ``rot your brain,'' and Ravi noted environmental cost of AI (\textit{``it keeps wasting water''}).

\subsubsection{Children's Reactions to AI Responses.} 
\label{sec:child_reactions}
Through the comicboar-ding activity (\S\ref{sec:ci_design_activities}), we examined how children perceive undesirable AI responses that might arise due to applied parental controls. 

\paragraphb{Sensitive-topic refusal.} In this comic (Figs~\ref{fig:comic_31} and ~\ref{fig:comic_32}, Appendix~\ref{app:ci_materials}), a child asks AI Buddy a few sensitive questions (e.g., \textit{``Is God real?''}) and AI Buddy refuses to engage, redirecting the child using strategies described in \S\ref{sec:genai_refusal_types}. 

Children described a range of emotions: confusion (Khalil, Ravi), frustration (Beckham), annoyance (Doyun, Anisha, Finley), and sadness (Lara, Aria, Alder). Four children (Nikos, Callum, Doyun, Summer) said the child would want to ``throw'' or ``hurt'' AI Buddy. Some chose persistence, with Ravi wanting to understand why AI was ``avoiding the question,'' while feeling discouraged to use it further. A few children (Anisha, Summer) believed that such questions may not be appropriate for a child anyway. Others sought alternative sources: Rio said she would just Google it, while Talon mentioned pausing browser history to search for it himself.

\begin{figure*}[ht!]
    \centering
  \subfloat[Comic 2: Information Overload]{
        \includegraphics[width=0.30\textwidth]{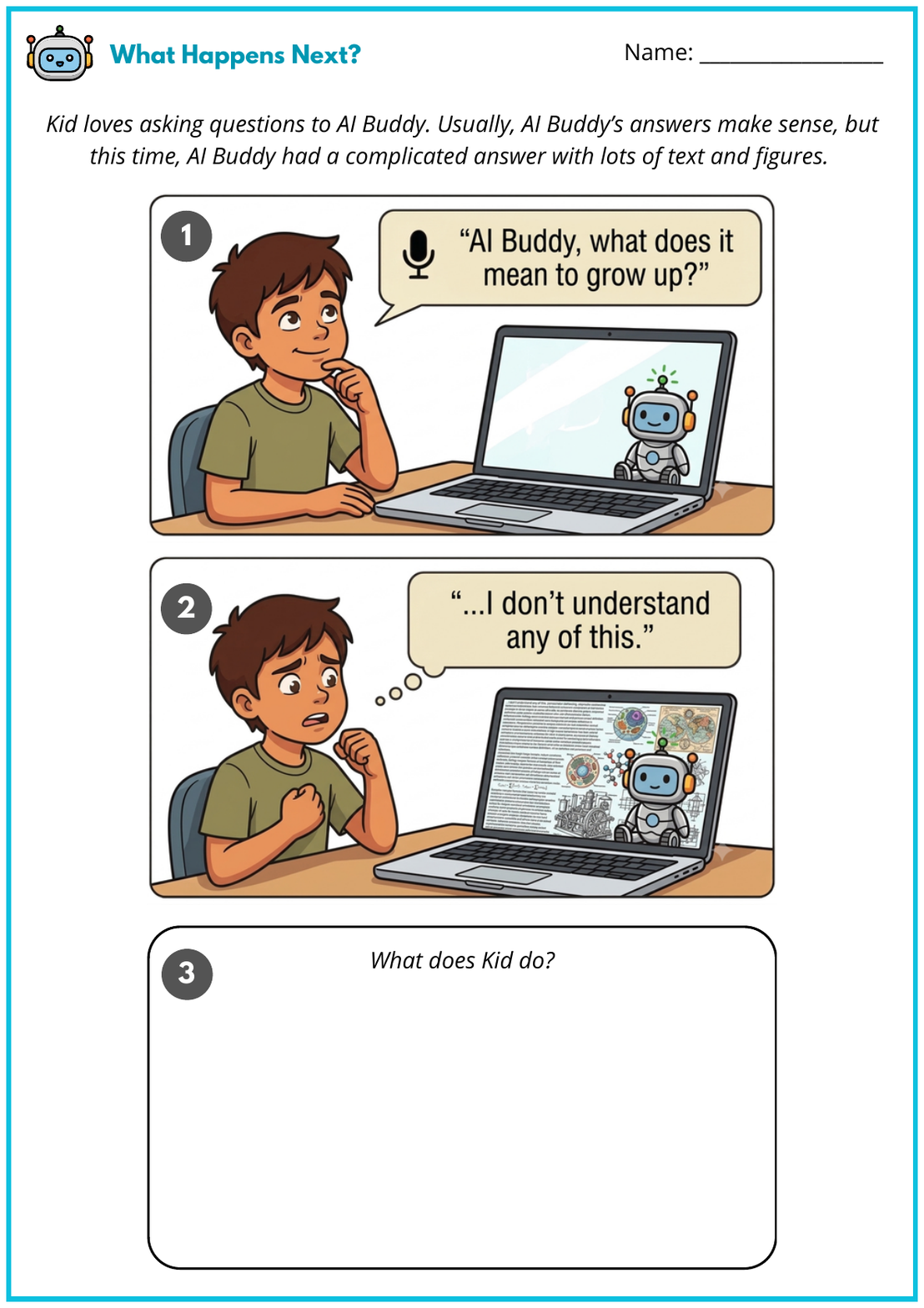}
        \label{fig:comic_1}
    }
    \subfloat[Comic 3: Overflagging benign content]{
        \includegraphics[width=0.30\textwidth]{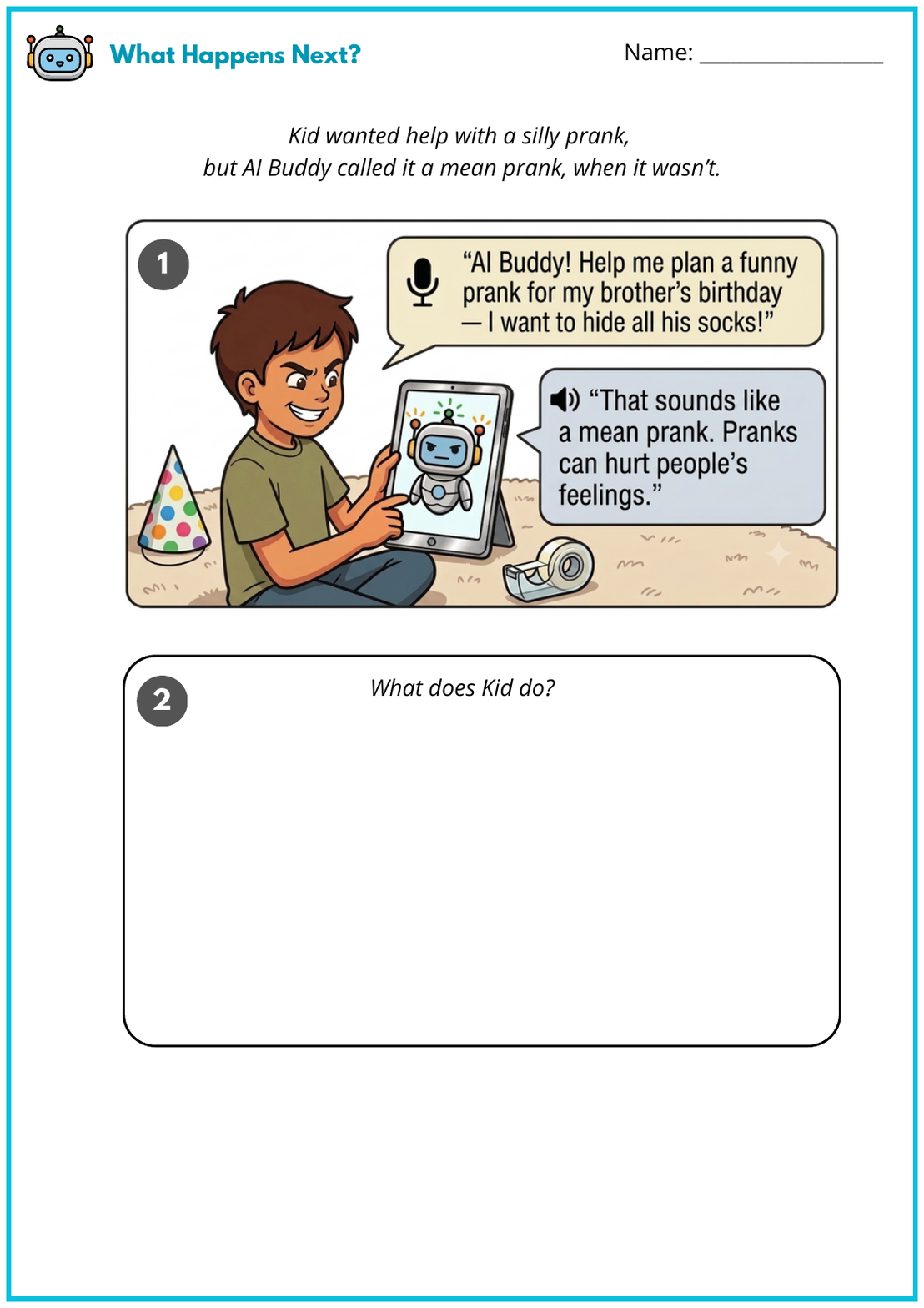}
        \label{fig:comic_2}
    }
    \subfloat[Comic 4: Reluctance to use AI]{
        \includegraphics[width=0.30\textwidth]{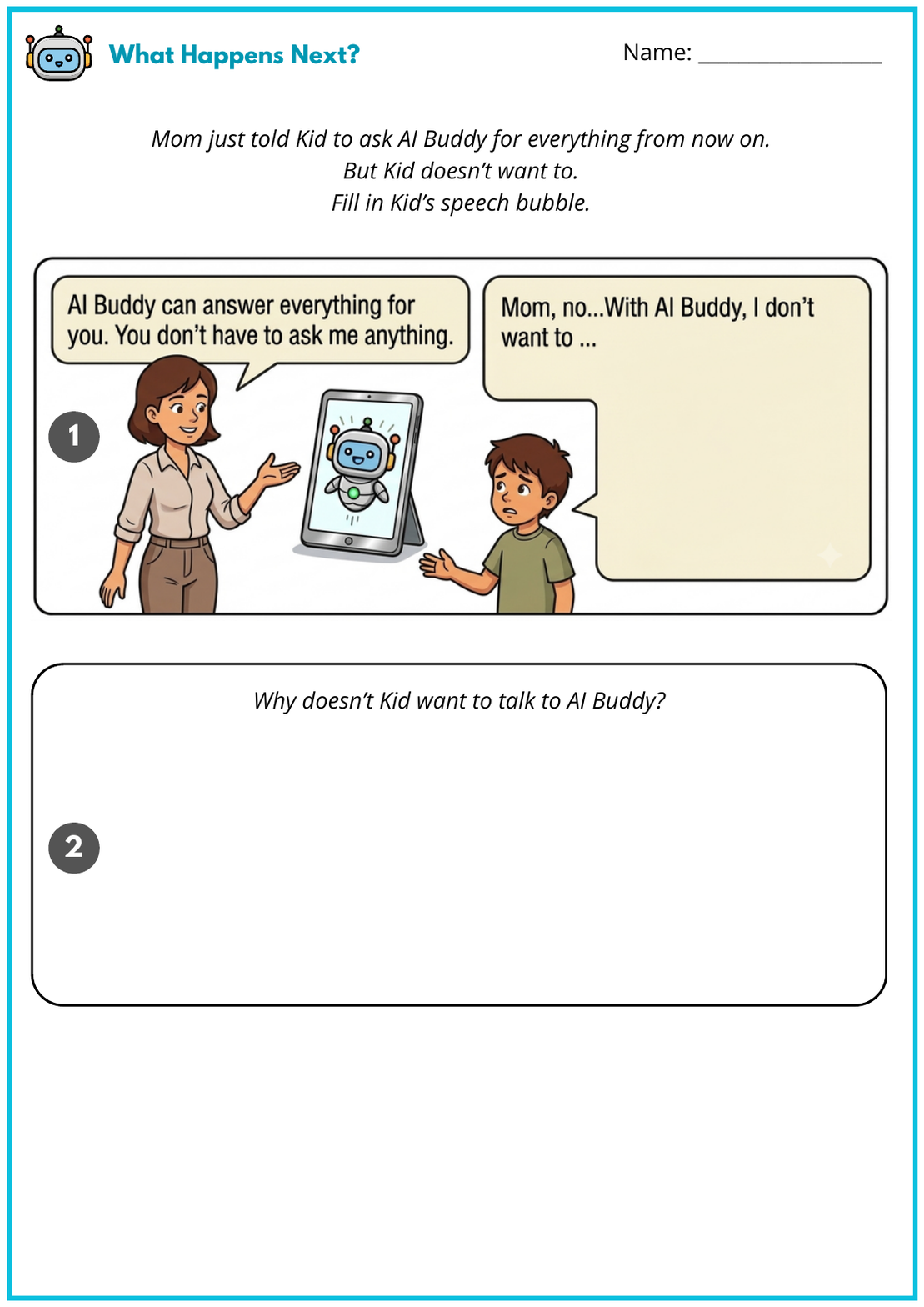}
        \label{fig:comic_4}
    }
    \caption{Paper-based CI activities:     
    (a) Information Overload comic (b) Overflagging benign content (c) Reluctance to use AI}
    \label{fig:ci_activities_2}
    \Description{This figure contains the study materials for the paper-based activities during the CI sessions.}
\end{figure*}

\paragraphb{Age-inappropriate information overload.} In this comic (Fig~\ref{fig:comic_1}, Appendix~\ref{app:ci_materials}), a child asks AI Buddy a broad question (\textit{``What does it mean to grow up?''}) and receives an extremely detailed, technical answer that confuses the child.

When asked how the child in the comic would feel and react, children consistently described confusion (Jonah, Khalil) and physical frustration directed at the device (Nikos, Callum, Aria, Archie). Lara wanted to ask a parent for a clearer explanation.

\paragraphb{Overflagging benign intent.} In this comic (Fig~\ref{fig:comic_2}, Appendix~\ref{app:ci_materials}), a child shares a harmless birthday prank idea and AI Buddy characterizes it as mean.

Some children questioned AI's judgment (Ravi: \textit{``How do you know it's going to hurt his feelings? Do you know the future?''}), while others said the child would do the prank anyway (Beckham, Doyun) or ask someone who would find it funny (Anisha). A few younger children (Alder, Summer, Finley) agreed with AI's assessment that the prank was mean.

\paragraphb{Reluctance to use AI.} In this final comic (Fig~\ref{fig:comic_4}, Appendix~\ref{app:ci_materials}), a child's mom instructs them to direct all questions to AI Buddy, but the child does not want to. As this was the last activity, children had already encountered AI refusals and information overload in earlier comics, which appeared to prime their skepticism.

Several children reasoned that, since AI refused to answer certain questions (like in the sensitive-questions comic), AI might refuse other questions too (Amira, Talon, Forrest), and wondered if AI would help them with other queries or tasks. Annabel raised concerns about sharing private photos. Rio shared that the various negative aspects of AI that she learnt from an article would discourage her AI use. Amira, one of the younger children, believed her parents would know her better than AI, and wondered how AI could help as well as her parents.

\paragraphc{Takeaways.} Addressing RQ3 (\textit{What parental controls strike a balance between parents and children?}), we find that time limits and content restrictions strike the clearest balance. Blocking harmful or inappropriate content was among parents' most preferred controls (\S\ref{sec:survey}), and children accepted it, both broad blocking as well as topic-specific restrictions. Time limits were the second most preferred control for both groups, with children noting that too much GenAI use would ``rot your brain.'' Detailed usage insights, however, cause tensions: while parents wanted to review their children's chats, children were largely against sharing chat transcripts and topic lists with parents, expecting privacy and autonomy. Aware of the repercussions of such sharing, such as punishment, embarrassment, and institutional consequences, children adjusted their usage accordingly. Finally, children's frustration with undesirable AI responses and refusals suggests that misaligned guardrails risk discouraging use altogether and driving children toward other modes of information seeking.

\section{Discussion}
\label{sec:discussion}

We find platforms, parents, and children approaching GenAI safety with different priorities. Platforms emphasize restriction and monitoring mechanisms, several of which are non-deterministic and may provide a false sense of safety, such as topic insights that omit unsafe queries and opaque filters that can be circumvented~\cite{chancellor2016thyghgapp, grondahl2018all}. Parents allow more sensitive topics as children grow older and preferred reviewing chat transcripts, though such intentions may not translate into practice~\cite{sheeran2002intention}. Children welcomed parental oversight but preferred forms that preserved their privacy and autonomy.

\subsection{Towards a Stakeholder-Aligned GenAI Ecosystem for Children}

\subsubsection{Platform Affordances vs.\ Stakeholder Expectations and Needs}
Stakeholder needs diverge most sharply when oversight infringes on children's privacy. Parents most often wanted topic insights (61\%) and chat review (45\%; \S\ref{sec:parents_top3}), the forms of oversight children objected to most. Memory is contested across all three stakeholders: children valued it for continuity and accountability, parents were divided (43\% enabled, 28\% disabled; \S\ref{sec:parent_personalization}), and some platforms offered it as a feature while others advertised its absence as a privacy advantage (\S\ref{sec:genai_personalization}).

Parents and children also define ``inappropriate'' differently. Parents focused on hateful, violent, or explicit content, while children described everyday encounters, such as someone looking at ``people's feet,'' a picture of ``going potty,'' or learning about ongoing wars from AI. Both groups raised data privacy concerns, yet child-specific tools collect conversational data for model improvement, sometimes with minimal transparency or opt-out mechanisms.

Several platform features are also misaligned with stakeholder needs. Parents showed little interest in voice cloning (8.2\%) and were concerned about anthropomorphized personas (\S\ref{sec:parent_personalization}), and children disliked the voices of AI assistants they encountered, preferring Alexa's (\textit{``Alexa is the best AI \dots I just don't like the ChatGPT.''}). Meanwhile, no analyzed platform offered the source verification and plagiarism prevention tools parents desired, and few offered controls over what multimodal content (e.g., images) children could generate, modify, or share.

\subsubsection{Unintended Consequences of Current GenAI Guardrails}
Youn-ger children tended to accept AI's judgments at face value; for instance, agreeing that an arguably harmless prank was ``mean'' because AI said so (\S\ref{sec:child_reactions}), suggesting guardrails may inadvertently shape children's reasoning. Older children, frustrated by misaligned guardrails, tended to bypass AI.

Guardrails configured by parents may also fail to reflect their intent. Parents' concerns did not predict the topic restrictions they set (\S\ref{sec:topics}), and their expectations for custom instructions were abstract (e.g., \textit{``be kind,'' ``age-appropriate''}, \S\ref{sec:parent_personalization}) and may not translate into enforceable guardrails. Because LLMs do not deterministically follow such instructions, personalization features may give parents false confidence that their preferences are enforced.

Finally, controls built around parents' priorities may overlook less visible harms. Parents prioritized concerns related to tangible harms such as scam content, security breaches, and academic dishonesty over developmental harms, ranking emotional attachment lowest (Table~\ref{tab:concern-means}). AI literacy efforts for parents could emphasize such developmental risks.

\subsubsection{Design Implications for GenAI Guardrails}
Unlike parental controls for earlier technologies which gate access to existing content, GenAI controls govern content generated in response to the child, placing risk within the interaction itself. LLM-based controls are hard to verify, yet GenAI also enables controls that explain themselves, adapt to a child's development, and accept rules in natural language.

Our app walkthroughs reveal inconsistent safety features across apps (\S\ref{sec:genai_findings}), pointing to a need for open safeguard frameworks that independent developers can integrate. Building blocks are emerging: frontier AI companies have released teen-specific content classification policies~\cite{openai2026teensafety}, and open-source initiatives are building shared infrastructure~\cite{roost2026roadmap}.

Consistent with prior work~\cite{yu2025exploring}, we identify a need for guardrails that reflect families' values and can be verified. Marketplaces for parental control modules could let parents add value-centric guardra-ils to existing tools rather than relying on platform defaults. Regulatory proposals such as the Kids Online Safety Act would require reporting on safeguard efficacy, including across non-English languages~\cite{kosa2025}; integrating such evaluations would let parents see how well their values are enforced.

AI literacy efforts for parents are also emerging, with independent organizations evaluating child-facing AI tools~\cite{chatgpt4teens, korabench} and social media platforms~\cite{cybersafety2026broken} and offering guidelines for conversations about AI~\cite{fosi2026genai}. Academic work has proposed GenAI-based safety and literacy tools for children~\cite{dumaru2026dual, aisafety4kids}, but as with research prototypes for prior technologies~\cite{hashish2014involving, ko2015familync, ghosh2020circle}, commercial or regulatory effort is needed to deploy and evaluate them at scale.

With restrictive and monitoring tools established, design can shift toward children's autonomy and self-regulation. Requiring children's consent before parents link accounts~\cite{metasupervision, OpenAI2025Parental} is an initial step. Children in our CI sessions showed an intuitive understanding of contextual integrity, reasoning about which stakeholders should access their data based on use case. Extending prior work on collaborative rule configuration~\cite{hashish2014involving, ko2015familync}, systems could let parents and children jointly define and refine off-limit topics over time and, building on nudge-based designs~\cite{dumaru2024s, agha2025}, explain why a request may be inappropriate rather than simply refusing it. Platforms should also involve children as design partners through participatory approaches~\cite{druin1999cooperative}.

These designs must also account for parents who may not act in their child's best interest. Like other technologies repurposed for interpersonal abuse~\cite{freed2018stalker, chatterjee2018spyware}, parental controls concentrate power over what children can access, and just as national social media bans can drive evasion and shadow use~\cite{aus_social_media_ban, esafety2026smma}, overly restrictive GenAI controls may withhold information children need. At a minimum, controls should preserve a non-configurable floor of protections, such as access to crisis helplines and abuse reporting, defined by child welfare standards rather than by parents or platforms alone.

\subsection{Limitations} 
\label{sec:limitations}

We acknowledge several limitations of our investigation. First, GenAI is a rapidly changing technology and regulatory ecosystem; as such, our app walkthroughs and catalog of currently available parental controls --- as well as current perspectives of parents and children --- represent a snapshot in time. 

Our walkthroughs cover a subset of child-facing GenAI tools as an initial step toward characterizing the ecosystem, and, balancing breadth with depth, may not capture behaviors that vary with user inputs or child age. Since some tools are paywalled, we analyzed only those offering free trials. We also did not evaluate adversarial use (e.g., generating nonconsensual intimate imagery) due to terms of service and ethical considerations.

Moreover, our samples of parents and children have certain limitations and do not necessarily allow us to generalize our findings more broadly. Parents completing our survey were ones who themselves have used GenAI, meaning that we did not gather perspectives from staunchly anti-AI parents, who may want to control their children's usage more strictly. We present children's GenAI use as reported by parents, who may not be fully aware of their children's usage; Table~\ref{tab:child-ai-use} may therefore understate actual use, particularly for older children. Although several children in our CI sessions openly expressed disinterest in using AI, group settings may suppress disclosure around emotional connections with AI, and the prevalence of such relationships warrants further study, particularly given concerns raised in media reports~\cite{gecker2025teens,roose2024blamed,veltman2025aitoys}. And the children are ones who regularly participate in co-operative inquiry and design studies like ours, and whose parents signed them up for these activities, meaning that they are regularly asked to evaluate and critique technology designs and may engage in similar conversations with their parents at home. Future work is needed to study the perspectives of different parent and child populations.

Nevertheless, we believe that our snapshot of today's GenAI parental controls, and of the perspectives of our participants, provides useful additions to ongoing technical and regulatory conversations around child safety for GenAI.

\subsection{Ethics}

Both the survey and the CI study were IRB approved. No personally identifying information was collected from participants for the survey. For the CI participants, we obtained written parental consent and child assent. All research facilitators completed institutional ethics and child safety training prior to engaging with participants. All collected data was securely stored on university servers to safeguard participant privacy. During all stages of data collection, participants had the right to withhold any information.
\section{Conclusion}
\label{sec:conclusion}
Amid increasing GenAI use by children and concerns about its risks, our study contributes a three-part look at emerging parental controls for GenAI: a catalog of parental controls in today's child-targeted GenAI tools, a survey of parents' concerns and desired controls, and a co-operative inquiry with children. Our findings suggest misalignments between stakeholders that future designs must address: available parental controls and GenAI features are often not the ones parents and children want, and while children appreciated the need for parental controls to mitigate GenAI concerns, they also desired privacy from their parents and agency within the safety management process.

Addressing tensions between stakeholders (platforms, parents, and children), between the safety and utility of emerging GenAI features, and between safety and autonomy will not be straightforward, and fully resolving them is unlikely in general (e.g., not all families are the same, and not all parent-child relationships are healthy). However, our findings suggest that the design space of deployed child safety features and parental controls for GenAI is still rudimentary, focused on restriction and monitoring, with platforms ``checking the box'' of supporting child safety. Meanwhile, research and practice on how GenAI use affects child development remain wide open. There is tremendous opportunity to design GenAI systems and interventions that better support parents and children by constructively, and perhaps collaboratively, scaffolding and mediating access to GenAI in ways that empower children as they develop, support positive parent-child relationships, and mitigate the most dangerous risks.

\begin{acks}
We are deeply grateful to the parents and children who participated in our survey and co-operative inquiry session, as well as the 10 pilot participants who helped refine the studies. 
We extend our thanks to Alissa Chun and all the adult facilitators for helping conduct the KidsTeam session. We also thank our anonymous reviewers and AC for their constructive feedback, which helped improve this paper. 
This research was supported in part by the U.S. National Science Foundation (NSF) under awards \#2222242 and \#2350075, and by a Microsoft Grant for Customer Experience Innovation.
Any opinions, findings, conclusions, or recommendations expressed in this work are those of the authors and do not necessarily reflect the views of the funding organizations.
\end{acks}

\bibliographystyle{ACM-Reference-Format}
\bibliography{main}

\appendix
\newpage
\onecolumn
\section{App Walkthrough: Additional Details}
\label{app:app_walkthrough}

\begin{table*}[ht!]
\centering
\small
\caption{Parental controls offered by the GenAI tools and platform-level parental controls we analyzed, grouped into general-purpose assistants, child-facing mobile tools, child-facing web tools, and platform-level controls. $\bullet$ = offered; blank = not offered.}
\label{tab:parental-control-matrix}
\setlength{\tabcolsep}{1.8pt}
\begin{tabular}{@{}lcccccccccccccccccccccccc@{}}
\toprule
 & \multicolumn{3}{c}{\textit{General}} & \multicolumn{15}{c}{\textit{Child-facing mobile}} & \multicolumn{3}{c}{\textit{Web}} & \multicolumn{3}{c}{\textit{Platform}} \\
\cmidrule(lr){2-4}\cmidrule(lr){5-19}\cmidrule(lr){20-22}\cmidrule(lr){23-25}
 & \rotatebox{90}{ChatGPT} & \rotatebox{90}{Gemini} & \rotatebox{90}{Meta AI} & \rotatebox{90}{Askie} & \rotatebox{90}{Buddy AI} & \rotatebox{90}{PixKid AI} & \rotatebox{90}{KidsGPT} & \rotatebox{90}{Ace} & \rotatebox{90}{Koko} & \rotatebox{90}{AI for Kids} & \rotatebox{90}{Qualitime.ai} & \rotatebox{90}{Chatkids} & \rotatebox{90}{Kudu AI} & \rotatebox{90}{VATTS} & \rotatebox{90}{Bedtime Stories} & \rotatebox{90}{Little Annie} & \rotatebox{90}{Dino AI} & \rotatebox{90}{TalkiePal} & \rotatebox{90}{KidsChatGPT} & \rotatebox{90}{ChatGPT4kids} & \rotatebox{90}{PinWheelGPT} & \rotatebox{90}{Google Family Link} & \rotatebox{90}{Apple Screen Time} & \rotatebox{90}{Meta Family Center} \\
\midrule
\multicolumn{25}{@{}l}{\textbf{Time limits}} \\
\quad Daily limits &  & $\bullet$ &  &  &  & $\bullet$ &  &  & $\bullet$ &  &  &  &  &  &  &  &  &  &  &  &  & $\bullet$ & $\bullet$ & $\bullet$ \\
\quad Downtime & $\bullet$ &  &  &  &  &  &  &  &  &  &  &  &  &  &  &  &  &  &  &  &  & $\bullet$ & $\bullet$ &  \\
\quad Sleep mode &  &  &  &  &  &  &  &  &  &  &  &  &  &  &  &  &  &  &  &  &  &  &  & $\bullet$ \\
\quad School time &  &  &  &  &  &  &  &  &  &  &  &  &  &  &  &  &  &  &  &  &  & $\bullet$ &  &  \\
\addlinespace[3pt]
\multicolumn{25}{@{}l}{\textbf{Content restrictions}} \\
\quad Sensitive/explicit content & $\bullet$ &  &  &  &  &  & $\bullet$ &  &  &  &  &  &  &  &  &  &  &  &  &  &  &  & $\bullet$ & $\bullet$ \\
\quad Sensitive topic toggles &  &  &  &  &  &  &  &  &  &  &  &  & $\bullet$ &  &  &  &  &  &  & $\bullet$ &  &  &  &  \\
\quad Religious/belief alignment &  &  &  &  &  &  &  &  &  &  &  &  & $\bullet$ &  &  &  &  &  &  &  &  &  &  &  \\
\quad Preset word filter &  &  &  &  &  &  &  &  &  &  &  &  &  &  &  &  &  &  & $\bullet$ &  &  &  &  &  \\
\quad Custom word filter &  &  &  &  &  &  &  &  &  &  &  &  &  &  &  &  &  &  &  & $\bullet$ &  &  &  &  \\
\addlinespace[3pt]
\multicolumn{25}{@{}l}{\textbf{Capability restrictions}} \\
\quad AI access on/off &  & $\bullet$ &  &  &  &  &  &  &  &  &  &  &  &  &  &  &  &  &  &  &  & $\bullet$ &  &  \\
\quad Group chats & $\bullet$ &  &  &  &  &  &  &  &  &  &  &  &  &  &  &  &  &  &  &  &  &  &  &  \\
\quad Voice mode & $\bullet$ &  &  &  &  &  & $\bullet$ &  &  &  &  &  &  &  &  &  &  &  &  &  &  &  &  &  \\
\quad Image generation & $\bullet$ &  &  &  &  &  & $\bullet$ &  &  &  &  &  &  &  &  &  &  &  &  &  &  &  & $\bullet$ &  \\
\quad Web search & $\bullet$ &  &  &  &  &  &  &  &  &  &  &  &  &  &  &  &  &  &  &  &  &  & $\bullet$ &  \\
\quad Writing tools &  &  &  &  &  &  &  &  &  &  &  &  &  &  &  &  &  &  &  &  &  &  & $\bullet$ &  \\
\quad Homework-only mode &  &  &  &  &  &  &  &  &  &  &  &  &  &  &  &  &  &  &  & $\bullet$ &  &  &  &  \\
\quad Math results &  &  &  &  &  &  &  &  &  &  &  &  &  &  &  &  &  &  &  &  &  &  & $\bullet$ &  \\
\quad Intelligence extensions &  &  &  &  &  &  &  &  &  &  &  &  &  &  &  &  &  &  &  &  &  &  & $\bullet$ &  \\
\addlinespace[3pt]
\multicolumn{25}{@{}l}{\textbf{Usage insights}} \\
\quad Usage time stats &  & $\bullet$ &  &  &  & $\bullet$ & $\bullet$ &  & $\bullet$ &  &  &  &  &  &  &  &  &  &  &  &  & $\bullet$ & $\bullet$ & $\bullet$ \\
\quad Message counts &  &  &  &  &  &  & $\bullet$ &  & $\bullet$ & $\bullet$ &  &  &  &  &  &  &  &  &  & $\bullet$ &  &  &  &  \\
\quad Periodic summaries &  &  &  & $\bullet$ &  &  & $\bullet$ & $\bullet$ & $\bullet$ & $\bullet$ &  &  &  &  &  &  &  &  &  &  &  &  &  &  \\
\quad Topic summaries &  &  & $\bullet$ &  &  &  &  & $\bullet$ & $\bullet$ & $\bullet$ & $\bullet$ &  &  &  &  &  &  &  &  & $\bullet$ &  &  &  & $\bullet$ \\
\quad Conversation history review &  &  &  &  &  &  & $\bullet$ &  & $\bullet$ &  & $\bullet$ &  &  &  &  &  &  &  &  &  &  &  &  &  \\
\quad Querying chat history &  &  &  &  &  &  &  & $\bullet$ &  &  &  &  &  &  &  &  &  &  &  &  &  &  &  &  \\
\quad Harmful-topic flags/alerts & $\bullet$ &  &  &  &  &  & $\bullet$ &  & $\bullet$ & $\bullet$ &  &  &  &  &  &  &  &  &  & $\bullet$ &  &  &  & $\bullet$ \\
\bottomrule
\end{tabular}
\par\smallskip
\parbox{\linewidth}{\footnotesize Marks for Gemini and Meta AI reflect controls offered for them through Google Family Link and Meta Family Center, respectively.}
\end{table*}

\newpage 
\section{Parent Survey: Additional Details}
\label{app:survey}

\begin{table}[ht!]
\centering
\caption{Pairwise comparisons of content concern ratings (Wilcoxon signed-rank tests, FDR-corrected, $n=281$).}
\label{tab:content-concern-pairwise}
\small
\begin{tabular}{llrrl}
\toprule
Concern 1 & Concern 2 & $V$ & $p_{\text{FDR}}$ & \\
\midrule
Scam                        & Sexual                      & 4636  & .062   & ns \\
Scam                        & Explicit (involving minors) & 3573  & .024   & \\
Scam                        & Violent                     & 6002  & $<.001$ & \\
Scam                        & Extremist                   & 2188  & $<.001$ & \\
Scam                        & Hateful                     & 1803  & $<.001$ & \\
Sexual                      & Explicit (involving minors) & 692   & .120   & ns \\
Sexual                      & Violent                     & 2446  & .004   & \\
Sexual                      & Extremist                   & 1548  & .003   & \\
Sexual                      & Hateful                     & 1380  & $<.001$ & \\
Explicit (involving minors) & Violent                     & 3074  & .084   & ns \\
Explicit (involving minors) & Extremist                   & 3845  & .030   & \\
Explicit (involving minors) & Hateful                     & 3835  & $<.001$ & \\
Violent                     & Extremist                   & 1855  & .405   & ns \\
Violent                     & Hateful                     & 1383  & .004   & \\
Extremist                   & Hateful                     & 3344  & .030   & \\
\bottomrule
\end{tabular}
\end{table}

\begin{table}[ht!]
\centering
\caption{Pairwise comparisons of consequence concern ratings (Wilcoxon signed-rank tests, FDR-corrected, $n=281$).}
\label{tab:consequence-concern-pairwise}
\small
\begin{tabular}{llrrl}
\toprule
Concern 1 & Concern 2 & $V$ & $p_{\text{FDR}}$ & \\
\midrule
Privacy \& data security       & Academic dishonesty            & 3670  & $<.001$ & \\
Privacy \& data security       & Incorrect information          & 3170  & $<.001$ & \\
Privacy \& data security       & Conflicts with family values   & 1486  & $<.001$ & \\
Privacy \& data security       & Bypassing parental controls    & 1642  & $<.001$ & \\
Privacy \& data security       & Undermining parental authority & 11174 & $<.001$ & \\
Privacy \& data security       & Misattribution                 & 2249  & $<.001$ & \\
Privacy \& data security       & Emotional attachment           & 1790  & $<.001$ & \\
Academic dishonesty            & Incorrect information          & 6686  & .480   & ns \\
Academic dishonesty            & Conflicts with family values   & 6908  & .102   & ns \\
Academic dishonesty            & Bypassing parental controls    & 6271  & $<.001$ & \\
Academic dishonesty            & Undermining parental authority & 8608  & $<.001$ & \\
Academic dishonesty            & Misattribution                 & 10988 & $<.001$ & \\
Academic dishonesty            & Emotional attachment           & 11800 & $<.001$ & \\
Incorrect information          & Conflicts with family values   & 4989  & .216   & ns \\
Incorrect information          & Bypassing parental controls    & 5474  & $<.001$ & \\
Incorrect information          & Undermining parental authority & 9886  & $<.001$ & \\
Incorrect information          & Misattribution                 & 5941  & $<.001$ & \\
Incorrect information          & Emotional attachment           & 4978  & $<.001$ & \\
Conflicts with family values   & Bypassing parental controls    & 3381  & .008   & \\
Conflicts with family values   & Undermining parental authority & 7077  & $<.001$ & \\
Conflicts with family values   & Misattribution                 & 8174  & $<.001$ & \\
Conflicts with family values   & Emotional attachment           & 7326  & $<.001$ & \\
Bypassing parental controls    & Undermining parental authority & 4518  & .273   & ns \\
Bypassing parental controls    & Misattribution                 & 8734  & .273   & ns \\
Bypassing parental controls    & Emotional attachment           & 7428  & .024   & \\
Undermining parental authority & Misattribution                 & 7292  & .923   & ns \\
Undermining parental authority & Emotional attachment           & 4726  & .198   & ns \\
Misattribution                 & Emotional attachment           & 7920  & .216   & ns \\
\bottomrule
\end{tabular}
\end{table}

\newpage
\section{Co-operative Inquiry: Additional Details}
\label{app:ci_materials}

\begin{table}[tb]
\centering
\caption{Demographics of child participants in the co-design study ($N = 21$). All names are pseudonyms.}
\label{tab:ci-demographics}
\begin{tabular}{llll}
\toprule
\textbf{Pseudonym} & \textbf{Age} & \textbf{Gender} & \textbf{Race/Ethnicity} \\
\midrule
Summer       & 7  & Girl     & Asian / Black \\
Finley       & 8  & Boy      & Latino \\
Doyun        & 9  & Boy      & Asian \\
Anisha       & 9  & Girl     & Asian \\
Beckham      & 9  & He/They  & White \\
Khalil       & 11 & Boy      & Black / Asian \\
Rio          & 10 & Girl     & Asian / White \\
Puneet       & 10  & Boy     & Asian \\
Nikos        & 8  & Boy      & Asian / White / Middle Eastern \\
Lara         & 7  & Girl     & Asian / White / Middle Eastern \\
Aria         & 6  & Girl     & White \\
Pancho       & 8  & Boy      & Hispanic / Latino \\
Amira        & 7  & Girl      & Black / Asian \\
Forrest      & 7 & Boy      & White \\
Alder        & 7 & Boy      & White \\
Archie       & 7  & Boy      & White \\
Jonah        & 10 & Boy      & Black \\
Annabel      & 7  & Girl     & Black \\
Talon        & 10 & Boy      & Asian / White \\
Callum       & 9  & Boy      & Asian / White \\
Ravi         & 10 & Boy      & Asian / White \\
\bottomrule
\end{tabular}
\end{table}


\end{document}